\pdfoutput=1
\documentclass[11pt]{article}

\usepackage[preprint]{acl}
\usepackage{times}
\usepackage{latexsym}
\usepackage[T1]{fontenc}
\usepackage[utf8]{inputenc}
\usepackage{microtype}
\usepackage{inconsolata}
\usepackage{graphicx}
\usepackage{booktabs}
\usepackage{multirow}
\usepackage{array}
\usepackage{amsmath}
\usepackage{amssymb}
\usepackage{amsthm}
\usepackage{placeins}
\usepackage{etoolbox}
\newcommand{\tabunderline}[1]{\setbox0\hbox{#1}\rlap{\rule[-0.9pt]{\wd0}{0.35pt}}\box0}
\AtBeginEnvironment{table}{\let\underline\tabunderline}
\AtBeginEnvironment{table*}{\let\underline\tabunderline}

\newtheoremstyle{named}{\topsep}{\topsep}{\itshape}{0pt}{\bfseries}{.}{.5em}%
  {\thmname{#1}\thmnumber{ #2}\thmnote{. #3}}
\theoremstyle{named}
\newtheorem{proposition}{Proposition}
\newtheorem{corollary}{Corollary}
\newtheorem{lemma}{Lemma}

\graphicspath{{fig/}}
\renewcommand{\dbltopfraction}{0.97}
\renewcommand{\textfraction}{0.03}

\title{Disagree to Deploy: Discordance Retrieval\\
       for Sparse Evaluation of LLMs}

\author{
 \textbf{Yanchao Li\textsuperscript{1,2}},
 \textbf{Jiaqing Xie\textsuperscript{2}},
 \textbf{Yusu Zhang\textsuperscript{2}},
 \textbf{Yi Ban\textsuperscript{1,2}},
 \textbf{Ben Gao\textsuperscript{2}},
\\
 \textbf{Xin Chen\textsuperscript{3}},
 \textbf{Bo Chen\textsuperscript{3}},
 \textbf{Tianfan Fu\textsuperscript{1,2,*}},
 \textbf{Zhongyu Huang\textsuperscript{2,*}}
\\
\\
 \textsuperscript{1}Nanjing University,
 \textsuperscript{2}Shanghai Artificial Intelligence Laboratory,
 \textsuperscript{3}Suzhou Laboratory
\\
 \small{\textsuperscript{*}Corresponding authors}
}

\begin{document}
\maketitle

\begin{abstract}
Evaluating every new LLM on every benchmark is costly. Sparse
evaluation instead estimates a model's full score from a few answers, learning
from public leaderboard records of past models. These estimates lean towards
past models and underestimate strong new models in particular. We trace this
bias to retrieving the scores of similar past models, and show theoretically
and empirically that retrieving their corrections, or discordance, reduces it.
We propose DiscoRD (Discordance Retrieval for Deployment), a framework that
reads these records as an evaluation memory and learns how far to trust the
discordance of similar past models. Across the Open LLM Leaderboard, WILD,
DataDecide and AlpacaEval benchmark collections, DiscoRD is more accurate than the
baselines in nearly all settings and ranks strong models more reliably.
Trusting discordance also improves some other published methods. We also find
that combining methods that choose their own questions costs several times the
reported budget, while DiscoRD is more accurate at equal cost. These results
show that public leaderboards can serve as an evaluation memory, where
discordance helps sparse evaluation recognise models that move beyond the past.
Code is available at \url{https://github.com/LiZaiyuan0619/DiscoRD}.

\end{abstract}

\section{Introduction}
\label{sec:intro}

\begin{figure}[t]
  \centering
  \includegraphics[width=\columnwidth]{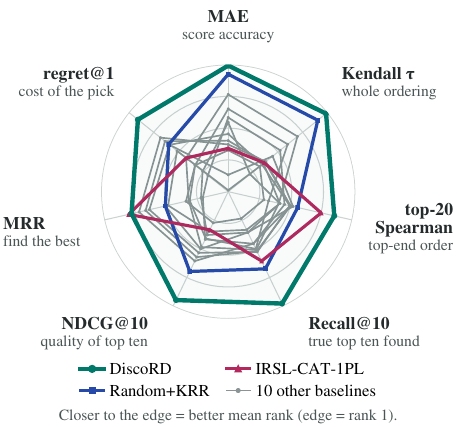}
  \caption{%
    \textbf{Mean rank of DiscoRD and the twelve baselines on seven groups of
    metrics.} Each axis is one metric of a group in Appendix Table~\ref{tab:appendix-ranks}, averaged over the eleven settings of OLLB, WILD
    and DataDecide.
  }
  \label{fig:hero}
\end{figure}

Evaluating a new large language model (LLM) on a full suite of benchmarks is
expensive, and the cost recurs for every new model and every training
checkpoint \citep{liang2022holistic}. A common way to cut this cost is sparse
evaluation. It asks each new model a few questions per benchmark and estimates
its full score from the answers
\citep{pmlr-v235-maia-polo24a,ICLR2025_4ebc2658,zhang2026sparseeval}. Public
leaderboards already record how thousands of past models answer every question
\citep{open-llm-leaderboard-v1,open-llm-leaderboard-v2}. Sparse evaluation
methods learn from these records how to estimate a new model's score.

However, an
estimate learned from past models is pulled towards their level, and the
strongest new models are pulled the most. This bias persists as the new model
answers more questions. It matters most when the goal is to find the best model
\citep{perlitz-etal-2024-efficient}. Yet methods are usually compared by their
average error over all new models, so a method can do well on average and still
pick poorly. A natural remedy is to combine several methods into an ensemble.
Some of them choose different questions for each new model
\citep{pmlr-v267-li25bp,hofmann2025fluid}, so the ensemble makes the new model
answer all of these questions, at a cost above the reported budget.

We find that this bias depends on what an estimate takes from the past models
that answer most like the new one. An estimate that takes their scores is tied
to their level. An estimate can instead take their corrections, the gap between
each one's full score and its score on the same questions. It then rests on the
new model's own answers and can rise above every past model.

We propose DiscoRD (Discordance Retrieval for
Deployment). DiscoRD treats the records of past models as an evaluation memory
and retrieves the nearest past models for each new model. Taking their scores
is consensus retrieval, and taking their corrections is discordance retrieval.
The two err in different ways, so DiscoRD starts from a consensus estimate and
moves it towards discordance retrieval by a trust learned on held-out models. A
method that uses only consensus is the special case of zero trust. We prove
that consensus retrieval is capped by the best past model even as the budget
grows, with the largest loss on the strongest new model. The error of
discordance retrieval shrinks with closer neighbours and more
questions, at a rate that no estimate from the same information can improve on in the worst case. We also derive the trust that balances the bias of the first
against the noise of the second.

We evaluate DiscoRD on four benchmark collections, the Open LLM Leaderboard, WILD
\citep{krumdick2026costefficientestimationgeneralabilities}, DataDecide
\citep{magnusson2025datadecide} and AlpacaEval \citep{alpaca_eval}. It has the
lowest error in almost every setting and stays near the top on every group of
selection metrics (Figure~\ref{fig:hero}). Its lead holds across the number and
the choice of questions. These results make DiscoRD a more reliable
way to run sparse evaluation, especially when the goal is to pick the best
model. Our contributions are as follows.

\begin{enumerate}
  \setlength{\itemsep}{2pt}
  \item We identify why existing sparse evaluation methods underestimate the
        strongest new models. Estimates built from the scores of similar past
        models can hardly rise above the best of them, and we prove that for retrieved scores this limit remains as the budget grows. Estimates built from their corrections avoid it and attain the optimal worst-case error rate.
  \item We propose DiscoRD, which moves a consensus estimate towards
        discordance retrieval by a learned trust. Across four benchmark collections, it lowers the error and ranks the best models higher. Weaker published methods also gain from discordance retrieval.
  \item The gains of discordance retrieval come mainly from what the memory holds and grow with more independent past models, closer neighbours and more questions. They can be predicted before deployment.
  \item Estimation and selection metrics rank sparse evaluation methods differently, more so as the
        number of new models grows. Ensembles of methods that choose their own
        questions cost several times their reported budget, and DiscoRD is
        more accurate at equal cost.
\end{enumerate}

\begin{figure*}[t]
  \centering
  \includegraphics[width=\textwidth]{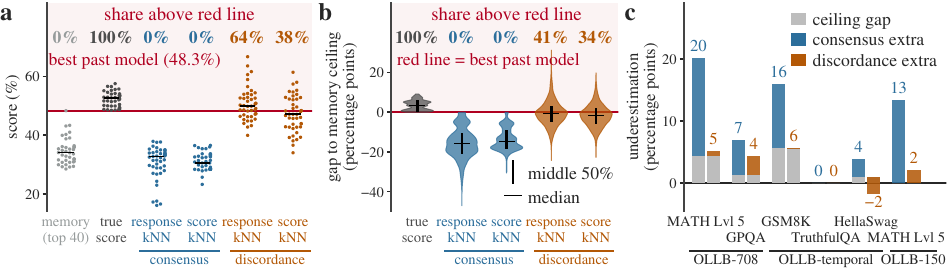}
  \caption{%
    \textbf{Consensus retrieval stays below the memory ceiling, and discordance retrieval can pass it.}
    (a)~One run on MATH Lvl 5 in OLLB-708. (b)~Every estimate for a candidate above the ceiling, over the
    six benchmarks of panel c. (c)~Median underestimation, split into the
    ceiling gap and the extra error of each family.
  }
  \label{fig:ceiling}
\end{figure*}

\section{Related Work}
\label{sec:related}

Most sparse evaluation methods fit item response models
\citep{lalor-etal-2016-building,NEURIPS2024_28236482}, representative
questions \citep{vivek-etal-2024-anchor}, regressions on anchor answers
\citep{bowyer2026efficientbenchmarkingjustfeature} or factors of a score
matrix \citep{zhang-etal-2024-collaborative} to the records of past models
before a candidate arrives. Some pick questions for each candidate as its
answers arrive \citep{hofmann2025fluid}. A few revisit the records for each
candidate, to find the past models that answer most like it
\citep{yuan-etal-2025-beyond-one} or to fit a correction on its anchor
questions \citep{zhang2026benchmarkpredictionfewerdata}. DiscoRD also revisits
the records for each candidate and takes the corrections of the past models
that answer most like it (Section~\ref{sec:discord}).

The difference estimator of survey sampling corrects the average of a
prediction for every item by its mean error on a small labelled sample
\citep{10.1214/16-STS589}. Recent work gives this estimate valid confidence
intervals \citep{angelopoulos2023predictionpoweredinference} and uses it to
evaluate LLMs with a judge model and a few human labels
\citep{NEURIPS2024_c9fcd02e}. 
Discordance retrieval is such a difference estimator, with the candidate's
nearest past models as its prediction. Consensus retrieval keeps only the
prediction, and Proposition~\ref{prop:ceiling} shows what dropping the
correction costs. Estimates with the lowest squared error can still rank
poorly \citep{gu2021invidiouscomparisonsrankingselection}, and studies of LLM
evaluation treat the full ranking, the best model and the scores as separate
goals \citep{perlitz-etal-2024-efficient}. Our estimation and selection metrics also rank sparse evaluation methods differently (Section~\ref{sec:analysis}), since a selection's regret
is bounded by the errors of two candidates (Proposition~\ref{prop:selection}).
Appendix~\ref{app:related} lists further work.

\begin{figure*}[t]
  \centering
  \includegraphics[width=\textwidth]{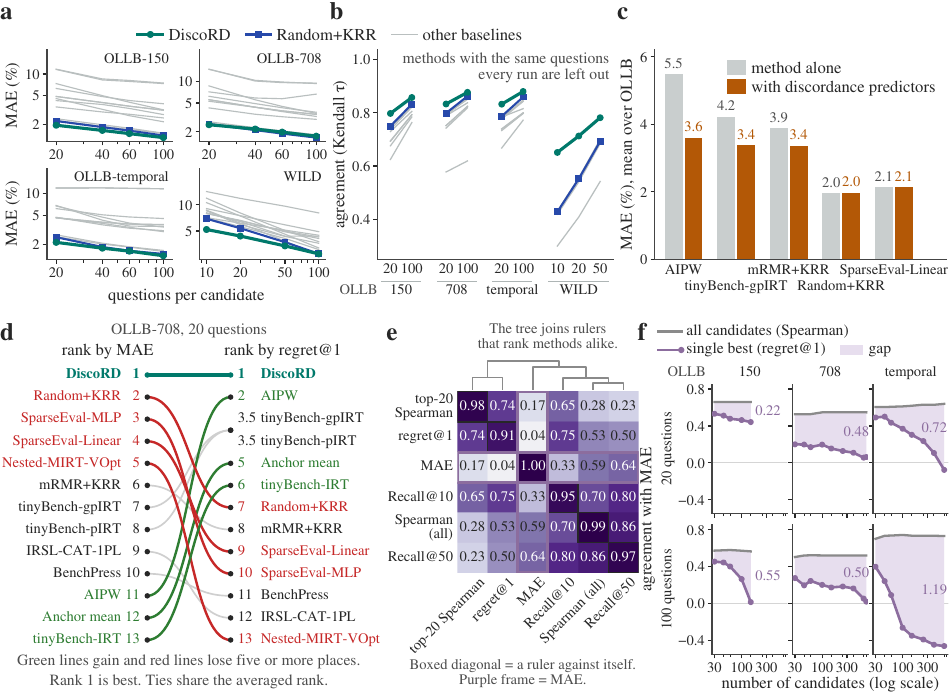}
  \caption{%
    \textbf{Error across budgets, rank stability and transfer to other
    estimators (a--c), and how the estimation and selection rulers order the
    methods (d--f).}
    (a)~MAE by budget. (b)~Agreement of the rankings from two sets of anchor
    questions. (c)~Five published methods alone and with the two discordance
    predictors. (d)~The thirteen methods ranked by MAE and by regret@1.
    (e)~Rank correlation between pairs of rulers, median of the six OLLB
    settings. (f)~Agreement with the MAE ranking as the candidates grow in
    number.
  }
  \label{fig:budget}
  \label{fig:stability}
  \label{fig:transfer}
  \label{fig:mismatch}
\end{figure*}

\begin{table*}[t]
  \centering
  \renewcommand{\arraystretch}{0.9}\footnotesize\setlength{\tabcolsep}{3.3pt}
  \begin{tabular*}{\textwidth}{@{\extracolsep{\fill}}lrrrrrrrrrrrrr@{}}
    \toprule
    \multirow{2}{*}{Method} & \multicolumn{2}{c}{OLLB-150} & \multicolumn{2}{c}{OLLB-708} & \multicolumn{2}{c}{\makebox[0pt]{OLLB-temporal}} & \multicolumn{3}{c}{WILD} & \multicolumn{2}{c}{DataDecide} & \multicolumn{2}{c}{\makebox[0pt]{AlpacaEval}} \\
    \cmidrule(lr){2-3}\cmidrule(lr){4-5}\cmidrule(lr){6-7}\cmidrule(lr){8-10}\cmidrule(lr){11-12}\cmidrule(lr){13-14}
    \hfill $A{=}$ & 20 & 100 & 20 & 100 & 20 & 100 & 10 & 20 & 50 & 20 & 100 & 20 & 100 \\
    \midrule
    \multicolumn{14}{@{}l}{\textit{MAE (\%) $\downarrow$}} \\
    AIPW & 7.34 & 3.17 & 8.66 & 3.59 & 6.68 & 3.47 & 8.66 & 6.13 & 3.83 & 5.84 & 2.54 & 4.23 & 1.83 \\
    Anchor mean & 11.56 & 7.35 & 14.73 & 9.35 & 11.73 & 11.49 & 10.56 & 7.44 & 4.60 & 8.50 & 3.58 & 5.42 & 2.24 \\
    BenchPress & 4.54 & 2.16 & 7.16 & 6.66 & 6.80 & 3.52 & 11.88 & 8.04 & 5.07 & 4.69 & 2.16 & 5.38 & 2.24 \\
    IRSL-CAT-1PL & 6.28 & 3.85 & 6.21 & 3.72 & 6.17 & 4.52 & 8.51 & 5.91 & 4.34 & 5.02 & 2.97 & 6.06 & 4.48 \\
    mRMR+KRR & 4.26 & 2.72 & 5.30 & 3.26 & 4.70 & 3.09 & 8.09 & 6.40 & 4.37 & 3.22 & 2.45 & 3.81 & 2.00 \\
    Random+KRR & \underline{2.21} & \underline{1.39} & \underline{2.55} & \textbf{1.65} & \underline{2.52} & \underline{1.49} & \underline{6.90} & \underline{5.38} & \underline{3.72} & \underline{2.91} & \underline{1.66} & 3.85 & 1.80 \\
    Nested-MIRT-VOpt & 3.47 & 2.44 & 4.28 & 2.96 & 4.64 & 3.00 & 7.11 & 6.15 & 5.12 & 3.26 & 2.20 & 4.79 & 2.24 \\
    SparseEval-MLP & 2.25 & 1.49 & 2.62 & 1.77 & 2.55 & 1.61 & 9.03 & 7.49 & 5.89 & 2.92 & 1.78 & 4.26 & 2.70 \\
    SparseEval-Linear & 2.38 & 1.50 & 2.74 & 1.81 & 2.71 & 1.66 & 7.04 & 5.61 & 4.11 & 3.12 & 1.79 & \underline{3.76} & \textbf{1.76} \\
    tinyBenchmarks-IRT & 11.66 & 7.48 & 14.82 & 9.48 & 11.73 & 11.49 & 14.16 & 11.82 & 9.62 & 16.42 & 10.40 & 8.31 & 3.70 \\
    tinyBenchmarks-pIRT & 4.86 & 3.13 & 5.57 & 3.48 & 4.64 & 3.75 & 7.94 & 6.54 & 4.98 & 4.27 & 2.82 & 4.48 & 2.48 \\
    tinyBenchmarks-gpIRT & 4.86 & 3.13 & 5.57 & 3.48 & 4.60 & 3.72 & 7.93 & 6.62 & 4.90 & 4.25 & 2.82 & 4.48 & 2.25 \\
    \midrule
    DiscoRD & \textbf{1.93} & \textbf{1.30} & \textbf{2.50} & \underline{1.73} & \textbf{2.14} & \textbf{1.41} & \textbf{5.20} & \textbf{4.38} & \textbf{3.37} & \textbf{2.87} & \textbf{1.60} & \textbf{3.69} & \underline{1.77} \\
    \midrule
    \multicolumn{14}{@{}l}{\textit{Recall@10 (\%) $\uparrow$}} \\
    AIPW & 68.6 & 75.9 & 24.6 & 39.9 & 32.5 & 56.3 & 50.9 & 60.6 & 71.7 & 60.4 & 79.0 & 92.0 & \underline{97.3} \\
    Anchor mean & 68.5 & 76.0 & 23.8 & 40.8 & 33.0 & 56.6 & 45.5 & 55.3 & 67.0 & 60.6 & 78.8 & 92.0 & \underline{97.3} \\
    BenchPress & 62.4 & 73.4 & 14.8 & 14.6 & 28.9 & 50.9 & 44.8 & 56.0 & 69.1 & 66.5 & 82.1 & 90.0 & 97.0 \\
    IRSL-CAT-1PL & 51.1 & 72.2 & 20.9 & \underline{49.4} & \underline{40.6} & \textbf{65.0} & 51.9 & 66.8 & 75.8 & 64.8 & 81.9 & \textbf{93.3} & 96.7 \\
    mRMR+KRR & 51.9 & 73.9 & 20.5 & 37.4 & 22.3 & 43.3 & 50.3 & 62.5 & 72.5 & 70.4 & 79.2 & \textbf{93.3} & 93.3 \\
    Random+KRR & \underline{72.5} & \underline{82.2} & 23.1 & 43.8 & 35.2 & 60.2 & 48.4 & 58.5 & 70.2 & 72.5 & 84.1 & \underline{92.7} & 96.0 \\
    Nested-MIRT-VOpt & 47.4 & 63.7 & 11.6 & 28.3 & 24.6 & 47.2 & \underline{55.0} & \underline{67.0} & \underline{76.2} & \textbf{76.7} & \textbf{86.2} & 86.7 & 90.0 \\
    SparseEval-MLP & 71.9 & 81.2 & 22.9 & 38.7 & 35.4 & 60.6 & 43.6 & 51.6 & 63.2 & 72.6 & 83.1 & 91.0 & \underline{97.3} \\
    SparseEval-Linear & 72.1 & 81.0 & 22.9 & 40.1 & 33.4 & 52.4 & 46.6 & 56.1 & 67.8 & 72.1 & 83.9 & 92.3 & 97.0 \\
    tinyBenchmarks-IRT & 68.7 & 76.1 & 23.5 & 39.9 & 33.0 & 56.6 & 49.0 & 53.5 & 61.9 & 52.0 & 58.4 & 90.0 & 93.3 \\
    tinyBenchmarks-pIRT & 68.9 & 76.2 & \underline{24.8} & 39.2 & 34.9 & 57.2 & 48.7 & 61.8 & 70.3 & 64.2 & 75.7 & 83.3 & 93.3 \\
    tinyBenchmarks-gpIRT & 68.9 & 76.2 & \underline{24.8} & 39.1 & 34.9 & 57.2 & 48.7 & 59.4 & 70.3 & 64.2 & 75.7 & 83.3 & 90.0 \\
    \midrule
    DiscoRD & \textbf{75.3} & \textbf{82.7} & \textbf{31.9} & \textbf{50.0} & \textbf{43.9} & \underline{62.9} & \textbf{65.5} & \textbf{71.5} & \textbf{77.8} & \underline{72.8} & \underline{84.4} & \textbf{93.3} & \textbf{98.0} \\
    \bottomrule
  \end{tabular*}
  \caption{\textbf{Main results on estimation and selection in four ecosystems.} Recall@10 is the share of the true top ten among the top ten estimates, and $A$ counts the anchor questions per benchmark. Best in bold, second best underlined.}
  \label{tab:cross-ecosystem}
\end{table*}

\section{Method}
\label{sec:method}

\subsection{Problem Setup}
\label{sec:prelim}

A benchmark is a set $\mathcal{Q}$ of $N$ questions, and model $m$ scores
$r_{mq} \in [0, 1]$ on question $q$. In sparse evaluation, a new model, the
candidate $c$, answers only a subset $\mathcal{A} \subset \mathcal{Q}$ of $A$
anchor questions. The cost of an evaluation is the number of distinct
questions a candidate answers. For any model $m$, the true score is
$y_m = \frac{1}{N} \sum_{q \in \mathcal{Q}} r_{mq}$ and the anchor mean is
$g_m = \frac{1}{A} \sum_{q \in \mathcal{A}} r_{mq}$.
An estimate can also draw on an evaluation memory $\mathcal{M}$ of past models
whose answers to every question are known. Public leaderboards already keep
such records, so the memory adds nothing to the cost. The task is to estimate
$y_c$ from the candidate's anchor answers and the memory.

\subsection{DiscoRD}
\label{sec:discord}

A past model that answers like the candidate tends to find the same questions
easy or hard, so its anchor mean should miss its full score by about as much
as the candidate's does. By contrast, its full score measures its own strength, so an estimate should take its level from the candidate's own answers and only the correction from neighbours.

DiscoRD turns this idea into an estimator that reads the memory at inference
time. Given a distance between models, let $N_k(c)$ be the $k$ past models
nearest to $c$. Their weights $w_j(c) \ge 0$ sum to one. Consensus retrieval
aggregates the neighbours' scores, and discordance retrieval aggregates their
local corrections $\delta_j = y_j - g_j$ on top of the candidate's own anchor
mean,
\begin{equation}
  \label{eq:retrieval}
  \begin{aligned}
    \hat{y}^{\mathrm{con}}_c &= \sum_{j \in N_k(c)} w_j(c)\, y_j ,\\
    \hat{y}^{\mathrm{dis}}_c &= g_c + \sum_{j \in N_k(c)} w_j(c)\, \delta_j
    = \hat{y}^{\mathrm{con}}_c + \Delta_c .
  \end{aligned}
\end{equation}
The discordance $\Delta_c = g_c - \sum_j w_j(c)\, g_j$ is how far the
candidate's anchor mean lies above the weighted anchor mean of its
neighbours. Consensus retrieval discards it, and discordance retrieval keeps
it. Keeping it lets a discordance estimate exceed every score in the memory.
Its error,
\begin{equation}
  \label{eq:dis-error}
  \hat{y}^{\mathrm{dis}}_c - y_c
  = \sum_{j \in N_k(c)} w_j(c)\,(\delta_j - \delta_c),
\end{equation}
depends only on how the neighbours' local corrections differ from the
candidate's own.

\begin{figure*}[t]
  \centering
  \includegraphics[width=\textwidth]{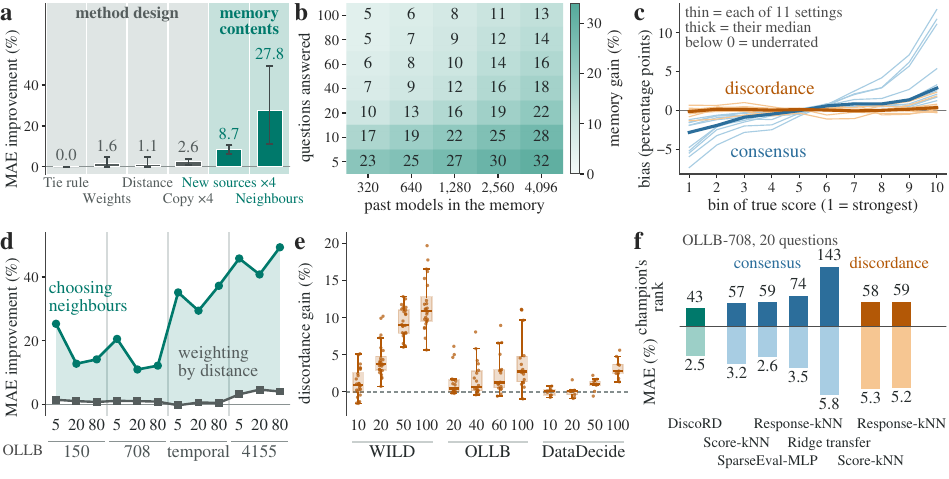}
  \caption{%
    \textbf{Sources of the gain (a, d), its scaling (b, e) and the pull on
    the strongest candidates (c, f).}
    (a)~Relative MAE improvement of a discordance predictor from four
    changes to its design and two to the memory, with the range over
    settings. (b)~Memory gain on subsamples of OLLB-4155. (c)~Bias by true
    score, for the median of the four consensus predictors and the mean of
    the two discordance predictors. (d)~The improvement from the nearest
    neighbours in (a), split into choosing them and weighting them by
    distance. (e)~Discordance gain per benchmark, relative to the
    estimator's error. (f)~The true champion's rank and the MAE of DiscoRD
    and its predictors.
  }
  \label{fig:attribution}
  \label{fig:scaling}
  \label{fig:shrinkage}
\end{figure*}

Consensus predictors use consensus retrieval or another estimate learned from
past models, such as a regression or a published estimator. All of them tend to pull estimates towards the scores of past models (Figure~\ref{fig:shrinkage}c). Discordance
predictors use discordance retrieval. DiscoRD fuses the two kinds with weights
$\alpha$ on the simplex. Each discordance prediction is a consensus prediction
plus a discordance term (Equation~\ref{eq:retrieval}), so the fused estimate is
\begin{equation}
  \label{eq:fusion}
  \hat{y}_c = \sum_{p} \alpha_p\, \hat{y}^{(p)}_c
  = \hat{y}^{\mathrm{cons}}_c
  + \sum_{d \in \mathcal{D}} \alpha_d\, \Delta^{(d)}_c ,
\end{equation}
where $\hat{y}^{\mathrm{cons}}_c$ is a convex combination of consensus
predictions and $\mathcal{D}$ indexes the discordance predictors. The weights
$\alpha_d$ are the trust that DiscoRD places in discordance. A method that uses only consensus is the special case $\alpha_d = 0$.

A validation set $\mathcal{V}$ of models with known scores chooses
the weights and the number of neighbours of each retrieval predictor, and the weights are smoothed towards equal weights. All predictors read the same
anchor answers, so the cost stays at $A$ questions per benchmark. In our main
instance, the consensus predictors include the published estimator
SparseEval-MLP \citep{zhang2026sparseeval} and a ridge regression across
benchmarks. Each of two distances gives a consensus and a discordance retrieval predictor (Appendix~\ref{app:discord}), and
Figure~\ref{fig:ceiling} compares the two families through these pairs.

\subsection{Theoretical Analysis}
\label{sec:theory}

Shrinkage estimates are spread more tightly than the true values they estimate
\citep{louis1984estimating,ghosh1992constrained}, and consensus retrieval is
such an estimate. Proposition~\ref{prop:ceiling} states what this costs at the
top of a candidate set (proofs in Appendix~\ref{app:proofs}). Let
$y_{\max} = \max_{j \in \mathcal{M}} y_j$ be the memory ceiling, and call the
top candidate by true score the champion $c^\ast$.

\begin{proposition}[Memory ceiling]
\label{prop:ceiling}
For any anchor set, distance and weights on the simplex,
$\hat{y}^{\mathrm{con}}_c \le y_{\max}$, so
$|\hat{y}^{\mathrm{con}}_c - y_c| \ge (y_c - y_{\max})_+$ at every budget,
even at $A = N$ where the anchor mean alone is exact. The bound is largest for
the champion, and
$\hat{y}^{\mathrm{con}}_{c^\ast} - \hat{y}^{\mathrm{con}}_c \le
y_{\max} - \hat{y}^{\mathrm{con}}_c$ for every other candidate $c$, whatever
the champion's true lead.
\end{proposition}

Consensus retrieval therefore errs where a user makes the decision, at the top
of the candidate set, whatever the budget. On real runs, consensus retrieval stays below the ceiling for every candidate above it, while discordance retrieval often passes it and underestimates much less
(Figure~\ref{fig:ceiling}b, c).

Discordance retrieval has no such cap. Its error in
Equation~\ref{eq:dis-error} shrinks with two quantities, the closeness of the neighbours and the number of questions. Let $s_{jc}$ be
the standard deviation of $r_{jq} - r_{cq}$ over the questions, and
$S_c = \sum_j w_j(c)\, s_{jc}$.

\begin{proposition}[Discordance error]
\label{prop:discordance}
\label{prop:rate}
If the anchor questions are drawn uniformly without replacement and the
weights are fixed before the draw, then
\[
  \mathbb{E}\,\bigl|\hat{y}^{\mathrm{dis}}_c - y_c\bigr|
  \;\le\; \sqrt{\frac{N-A}{(N-1)\,A}}\; S_c .
\]
Conversely, under this draw, for every memory, $N$ and $2 \le A \le N/2$, there are two candidates and an $S$ of order $A^{-1/2}$, with $S_c \le S$ for both at their nearest past model, such that every estimate from the anchor answers and the memory has an expected absolute error of at least $\frac{1}{32}\sqrt{(N-A)/((N-1)A)}\; S$ on one of them.
\end{proposition}

In the worst case, no estimate from the same information improves on this rate by more than a constant factor. With weights chosen from the draw, a similar bound holds with high probability (Appendix~\ref{app:proofs}).

Under the draw of
Proposition~\ref{prop:discordance} with fixed weights, consensus retrieval
stays the same for every draw, so its error is a fixed bias
$b_c = \hat{y}^{\mathrm{con}}_c - y_c$. Discordance retrieval is unbiased,
with variance $\sigma_c^2$. Earlier work combines an anchor-based estimate with
a model-based one for a similar reason \citep{pmlr-v235-maia-polo24a}.
Proposition~\ref{prop:trust} gives the trust $\beta$ that balances the two in
$\hat{y}^{\mathrm{con}}_c + \beta\, \Delta_c$.

\begin{proposition}[Trust in discordance]
\label{prop:trust}
Under the same draw, the mean squared error of
$\hat{y}^{\mathrm{con}}_c + \beta\, \Delta_c$ over the candidates is
$(1-\beta)^2\, \overline{b^2} + \beta^2\, \overline{\sigma^2}$, where bars
denote means over the candidates. It is smallest at
$\beta^\ast = \overline{b^2} \big/ \bigl(\overline{b^2} + \overline{\sigma^2}\bigr)$,
and this minimum is at most the error of either retrieval alone. At
$\beta^\ast$, the error is $1 - \beta^\ast$ times that of consensus
retrieval.
\end{proposition}

The trust therefore rises with closer neighbours, more questions and more candidates far above the ceiling (Appendix~\ref{app:proofs}). It is also the share of the consensus error that discordance removes, so a weaker consensus estimate gains a larger share. In practice the weights depend on the draw, and the best trust under squared error is then a least-squares slope (Appendix~\ref{app:proofs}). DiscoRD fits its trust on held-out models as the weights $\alpha_d$ of
Equation~\ref{eq:fusion}.

Selection depends on fewer errors than estimation. Let $\hat{c}$ be the top-ranked of $n$ candidates.

\begin{proposition}[Selection]
\label{prop:selection}
The regret $y_{c^\ast} - y_{\hat{c}}$ is at most
$|\hat{y}_{c^\ast} - y_{c^\ast}| + |\hat{y}_{\hat{c}} - y_{\hat{c}}|$, two errors that together weigh at most $2/n$ in the mean absolute error.
\end{proposition}

Estimation and selection metrics can therefore order methods differently, more
so as $n$ grows. Discordance retrieval has a high-probability regret bound (Appendix~\ref{app:proofs}).
\begin{table*}[t]
  \centering
  \renewcommand{\arraystretch}{0.9}\footnotesize\setlength{\tabcolsep}{4.0pt}
  \begin{tabular}{@{}lrrrrrrrrrrr@{}}
    \toprule
    \multirow{2}{*}{Method} & \multicolumn{2}{c}{OLLB-150} & \multicolumn{2}{c}{OLLB-708} & \multicolumn{2}{c}{\makebox[0pt]{OLLB-temporal}} & \multicolumn{3}{c}{WILD} & \multicolumn{2}{c}{\makebox[0pt]{DataDecide}} \\
    \cmidrule(lr){2-3}\cmidrule(lr){4-5}\cmidrule(lr){6-7}\cmidrule(lr){8-10}\cmidrule(lr){11-12}
    \hfill $A{=}$ & 20 & 100 & 20 & 100 & 20 & 100 & 10 & 20 & 50 & 20 & 100 \\
    \midrule
    \multicolumn{12}{@{}l}{\textit{Built up from no memory}} \\
    Anchor mean (no memory) & 11.56 & 7.35 & 14.73 & 9.35 & 11.73 & 11.49 & 10.56 & 7.44 & 4.60 & 8.50 & 3.58 \\
    Global correction & 8.75 & 4.30 & 10.53 & 5.35 & 8.56 & 4.63 & 8.77 & 6.22 & 3.90 & 5.98 & 2.59 \\
    Stratified correction, $Q{=}2$ & 5.55 & 3.06 & 6.16 & 3.28 & 5.51 & 3.64 & 7.83 & 5.79 & 3.76 & 4.93 & 2.33 \\
    Stratified correction, $Q{=}4$ & 3.88 & 2.40 & 4.25 & 2.57 & 4.19 & 3.21 & 7.53 & 5.67 & 3.72 & 4.35 & 2.18 \\
    Stratified correction, $Q{=}8$ & 3.08 & 2.09 & 3.47 & 2.35 & 3.54 & 2.90 & 7.50 & 5.72 & 3.80 & 4.08 & 2.11 \\
    Stratified correction, $Q{=}16$ & 2.76 & 1.95 & 3.16 & 2.24 & 3.28 & 2.73 & 7.56 & 5.94 & 4.02 & 3.94 & 2.08 \\
    Discordance Response-kNN & 5.09 & 2.72 & 5.24 & 2.89 & 4.42 & 2.66 & 8.62 & 6.24 & 3.95 & 3.46 & 1.93 \\
    Discordance Score-kNN & 5.19 & 2.84 & 5.31 & 2.97 & 4.91 & 2.94 & 8.88 & 6.32 & 3.96 & 5.26 & 2.33 \\
    \midrule
    DiscoRD & \textbf{1.93} & \textbf{1.30} & \textbf{2.50} & \underline{1.73} & \textbf{2.14} & \textbf{1.41} & \textbf{5.20} & \textbf{4.38} & \textbf{3.37} & \textbf{2.87} & \textbf{1.60} \\
    \midrule
    \multicolumn{12}{@{}l}{\textit{Ablations}} \\
    $-$ weight smoothing & \textbf{1.93} & \textbf{1.30} & \textbf{2.50} & \textbf{1.72} & \textbf{2.14} & \textbf{1.41} & \underline{5.42} & 4.57 & \underline{3.46} & \underline{2.88} & \underline{1.62} \\
    $-$ discordance predictors & \underline{1.95} & \underline{1.38} & 2.56 & 1.79 & \underline{2.19} & \underline{1.49} & 5.65 & 5.02 & 4.41 & \underline{2.88} & 1.68 \\
    $-$ weight smoothing, $-$ discordance predictors & \underline{1.95} & \underline{1.38} & \underline{2.55} & 1.78 & \underline{2.19} & \underline{1.49} & 5.76 & 5.12 & 4.46 & 2.89 & 1.68 \\
    Equal fusion weights & 2.47 & 1.63 & 2.92 & 2.16 & 2.59 & 1.77 & 5.43 & \underline{4.50} & 3.69 & 2.96 & \textbf{1.60} \\
    Best single predictor & 2.17 & 1.49 & 2.83 & 1.78 & 2.50 & 1.62 & 6.42 & 5.58 & 4.13 & 2.94 & 1.74 \\
    \bottomrule
  \end{tabular}
  \caption{\textbf{Ablation of DiscoRD in the eleven settings of OLLB, WILD and DataDecide.} All entries are MAE (\%), lower is better. $Q$ is the number of strata by anchor mean. Best in bold, second best underlined.}
  \label{tab:ladder}
\end{table*}

\section{Experiments}
\label{sec:experiments}

\subsection{Experimental Setup}
\label{sec:setup}

\paragraph{Benchmarks.}
We evaluate on four ecosystems, benchmark collections that record the answers
of many models to every question (Appendix~\ref{app:setup}). The Open LLM
Leaderboard (OLLB) gives three configurations, OLLB-150 with held-out models
as candidates, OLLB-708 with later uploads and OLLB-temporal with a split by
date. OLLB-4155, with a larger memory, serves Section~\ref{sec:ablation}. WILD
has 65 production models, among them closed frontier systems. DataDecide has
6,612 training checkpoints of small models, and AlpacaEval has open-ended
questions scored by a judge model.

\paragraph{Baselines and metrics.}
We compare DiscoRD with twelve published estimators from seven recent papers
(Appendix~\ref{app:baselines}). They span the anchor mean with or without a
fitted correction, item response models, regressions on the anchor answers and
matrix completion. We compute 31 metrics in seven groups, one for estimation
and six for selection (Appendix~\ref{app:metrics}). We call the two kinds the
estimation ruler and the selection ruler, and the body reports MAE (\%) for
the first and Recall@10, regret@1 and top-20 Spearman for the second.

\paragraph{Protocol.}
The splits keep a candidate's organisation (OLLB-150, OLLB-temporal, WILD)
or data mix (DataDecide) out of its memory. Each setting has 30
runs, three random seeds with ten sets of anchor questions each. Within a
run, every method answers $A$ questions per benchmark, the same ones unless it
chooses its own. On OLLB these are chosen as in SparseEval. Elsewhere they are drawn uniformly, as Proposition~\ref{prop:discordance} assumes.
Metrics use the candidates alone, and paired Wilcoxon tests with
Holm correction compare methods. DiscoRD adds about 0.15 seconds per benchmark
and run to fitting its estimator (Appendix~\ref{app:runtime}).

\subsection{Main Results}
\label{sec:main}

\textbf{DiscoRD leads on both estimation and selection across the four
ecosystems (Table~\ref{tab:cross-ecosystem}, Figure~\ref{fig:hero}).}
DiscoRD has the lowest MAE in almost every setting of
Table~\ref{tab:cross-ecosystem}, and no baseline is significantly more
accurate in any of them (Appendix Tables~\ref{tab:appendix-sig}
and~\ref{tab:appendix-alpaca}). In Figure~\ref{fig:hero}, it also stays near
the top in every group of metrics, while the strongest baseline changes
between groups (Appendix Table~\ref{tab:appendix-ranks}).

\textbf{The advantage is robust to the number and the choice of anchor
questions (Figure~\ref{fig:budget}a--b).} DiscoRD is the most accurate or nearly so at every budget (Figure~\ref{fig:budget}a). Given a second set of
anchor questions, its ranking changes least in almost every setting
(Figure~\ref{fig:stability}b, Appendix Table~\ref{tab:appendix-stability}).

\textbf{DiscoRD also generalises to some other published estimators
(Figure~\ref{fig:transfer}c).} Figure~\ref{fig:transfer}c fuses the two
discordance predictors with each of five published methods on OLLB, and
Appendix Table~\ref{tab:appendix-transfer} does the same on DataDecide. These
predictors read each method's own anchor questions, so the candidates answer
nothing more. The weaker methods gain more, and the two strongest keep their
accuracy, in line with Proposition~\ref{prop:trust}.

\begin{figure*}[t]
  \centering
  \includegraphics[width=\textwidth]{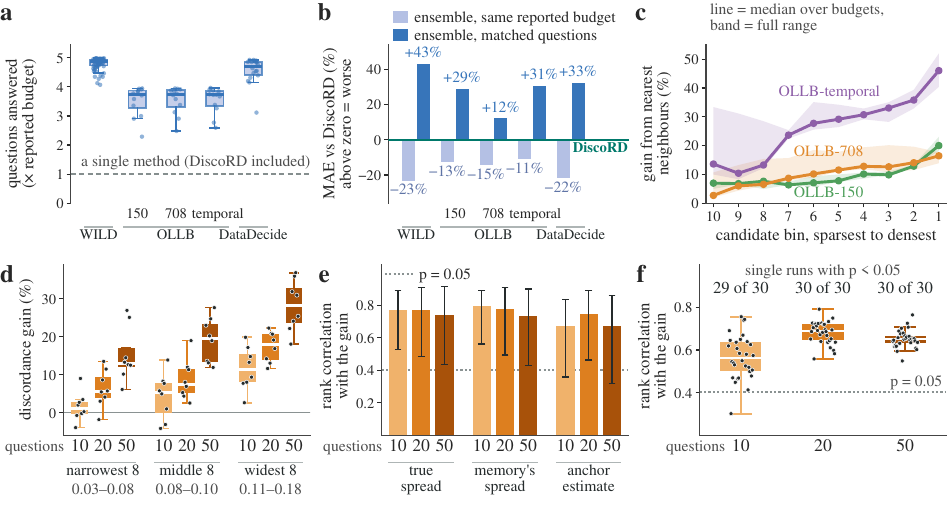}
  \caption{%
    \textbf{Cost of an ensemble of published methods (a, b) and when the
    discordance predictors pay off (c--f).}
    (a)~Questions each candidate answers under the ensemble, one point per
    benchmark and budget. (b)~The ensemble's MAE relative to DiscoRD's.
    (c)~Gain from the nearest neighbours over a stratified correction, by how
    close they are. (d)~Discordance gain relative to DiscoRD without the
    discordance predictors, for the 24 WILD benchmarks grouped by the spread
    estimated from the anchor answers. (e)~Rank correlation of that gain with
    each measure of spread, with bootstrap 95\% intervals. (f)~The same
    correlation from the anchor estimate of single runs.
  }
  \label{fig:cost}
  \label{fig:density}
  \label{fig:dispersion}
\end{figure*}

\subsection{Ablation Studies}
\label{sec:ablation}

\textbf{Both the discordance predictors and the fitted fusion contribute to
DiscoRD's accuracy (Table~\ref{tab:ladder}).} The upper block of
Table~\ref{tab:ladder} applies discordance retrieval
(Equation~\ref{eq:retrieval}) to ever more local neighbourhoods, from the
whole memory to the candidate's stratum of anchor means and its nearest
neighbours. Each of these corrections lowers the error of the anchor mean in
every setting, and DiscoRD is lower than all of them. In the lower block,
removing the two discordance predictors raises the error in every setting, and on OLLB it raises regret@1 more than MAE (Appendix~\ref{app:parts}). Equal weights and the best single predictor
on the validation set also raise the error almost everywhere
(Proposition~\ref{prop:trust}).

\textbf{A discordance predictor depends far more on the contents of the memory
than on its own design (Figure~\ref{fig:attribution}a, d).}
Figure~\ref{fig:attribution}a changes one part of a discordance predictor at a
time, either in its design or in what it reads from the memory. The design
changes move its error little, while the memory changes bring closer
neighbours and lower it far more (Appendix
Table~\ref{tab:appendix-memory-sources}). Figure~\ref{fig:attribution}d splits
the gain from the nearest neighbours into choosing them and weighting them by
distance. Choosing them carries almost all of this gain, and the gain grows
with the memory. These results follow Proposition~\ref{prop:discordance},
whose bound depends on the memory only through the neighbours it offers.

\textbf{DiscoRD gains more from a larger memory, and its discordance
predictors gain more as candidates answer more questions
(Figure~\ref{fig:scaling}b, e).} Figure~\ref{fig:scaling}b reports the memory gain, the error DiscoRD removes relative to its estimator alone, on subsamples of OLLB-4155. A larger memory offers closer neighbours, one
of the two quantities of Proposition~\ref{prop:discordance}.
Figure~\ref{fig:scaling}e reports the discordance gain, the error the discordance predictors remove. With more questions the memory has less to add
(Figure~\ref{fig:scaling}b), and more of what it adds comes from the
discordance predictors. This matches Proposition~\ref{prop:trust}, where the trust rises with the budget.

\subsection{Analysis}
\label{sec:analysis}

\textbf{The estimation ruler and the selection ruler order the methods
differently (Figure~\ref{fig:mismatch}d--f).} Ranked by MAE and by regret@1 in
one setting, DiscoRD comes first under both, while most other methods move by
five places or more (Figure~\ref{fig:mismatch}d). Figure~\ref{fig:mismatch}e clusters the rulers by how alike they rank the methods. Regret@1 and top-20 Spearman, the two rulers of the very top, form their own group far from MAE. MAE
drifts away from regret@1 as the candidates grow in number
(Figure~\ref{fig:mismatch}f). The top then weighs less in MAE
(Proposition~\ref{prop:selection}).

\textbf{Consensus predictors pull the strongest candidates down, and
discordance predictors far less (Figure~\ref{fig:shrinkage}c, f).} With the
candidates sorted by true score, the consensus predictors underrate the
strongest and overrate the weakest in every setting, while the discordance curve is much flatter (Figure~\ref{fig:shrinkage}c, Appendix~\ref{app:removal}).
 For selection, DiscoRD places the true champion higher than any of
its predictors, with the lowest error (Figure~\ref{fig:shrinkage}f).

\textbf{The reported budget understates the cost of an ensemble of published
methods, and at equal cost DiscoRD is more accurate (Figure~\ref{fig:cost}a,
b).} Several published methods choose their own questions, so an ensemble of them makes each candidate answer the union of their choices. Figure~\ref{fig:cost}a counts these questions, on average 3.3 to 4.9 times the reported budget. DiscoRD's predictors all read the same anchor questions, so its cost stays at the reported budget.
At the same reported budget the ensemble is more accurate, since it answers
several times more questions (Figure~\ref{fig:cost}b). At matched questions it is less accurate in every ecosystem and selects worse on WILD and OLLB.

\textbf{Discordance retrieval gains more for candidates with closer neighbours
and on benchmarks whose candidates spread more widely, and the anchor answers
reveal both before deployment (Figure~\ref{fig:density}c--f).} Estimates from
few questions are known to be more accurate for models similar to past ones
\citep{zhang2026benchmarkpredictionfewerdata}. On OLLB, the gain of the
nearest neighbours over a stratified correction rises with this similarity
(Figure~\ref{fig:density}c), in line with Proposition~\ref{prop:discordance}.
On WILD, benchmarks whose candidates spread more widely gain more from the discordance predictors (Figure~\ref{fig:dispersion}d). A wider spread places the strongest and weakest candidates farther from the bulk of the memory, where consensus predictors err more (Figure~\ref{fig:shrinkage}c). A larger consensus error in turn raises the trust in discordance (Proposition~\ref{prop:trust}). The spread estimated from the anchor answers
predicts the gain about as well as the true spread
(Figure~\ref{fig:dispersion}e). It stays predictive from a single run in
almost every case (Figure~\ref{fig:dispersion}f).

\section{Conclusion}
\label{sec:conclusion}

This paper revisits how sparse evaluation uses public leaderboard records of past models. We showed that taking the scores of similar
past models caps an estimate at the best of them, which holds strong new models
back. Taking their discordance lifts this cap, and DiscoRD trusts the
discordance as far as held-out models support. Across four benchmark collections, it estimates more accurately and
ranks strong models more reliably. Leaderboard records are more
than training data for an estimator. Read as an evaluation memory, they let a
new model be judged against past models that answer like it. As leaderboards
keep growing, what sparse evaluation reads from them may matter as much as how
its estimators are designed.

\section*{Limitations}
DiscoRD, like other sparse evaluation methods that learn from past models,
needs an evaluation memory. The memory holds the answers of many past models to
the same questions under the same evaluation protocol. Public leaderboards
already keep such records for widely used benchmarks. A new or private
benchmark, or a change of prompt format or scoring, first needs a set of models
evaluated on every question.

A new model that moves far beyond every past model leaves any method that
learns from past models little to compare it with. Discordance retrieval avoids
the memory ceiling (Proposition~\ref{prop:ceiling}), but its estimate of such a
model then rests mainly on the model's own few answers. No estimate built from
the same information can do much better in the worst case (Proposition~\ref{prop:rate}).

Our experiments cover English benchmarks with fixed questions, scored
automatically for correctness or by a judge model
\citep{NEURIPS2023_91f18a12}. Other languages, open-ended tasks judged by
people \citep{chiang2024chatbot} and interactive evaluations of agents
\citep{ICLR2024_e9df36b2} are left to future work. Like other sparse evaluation
methods, DiscoRD targets the score on the full benchmark. Flaws of the
benchmark itself, such as saturation \citep{kiela-etal-2021-dynabench} or
contamination \citep{sainz-etal-2023-nlp}, therefore carry over to its
estimates.

A sparse estimate rests on a few answers and carries some uncertainty. For a
decision with high stakes, such as releasing a model, the top few candidates can be evaluated in full before one is chosen. This adds a few full evaluations, whatever the number of candidates.

\section*{Ethical Considerations}
We use only the per-question scores that the four benchmark collections
release for public models, in line with their licences
(Appendix~\ref{app:data}). Our methods read no question text and no personal
information. Sparse evaluation reduces the compute spent on evaluating new
models and checkpoints. A sparse estimate can still misjudge a model, so a choice with high stakes should rest on full evaluations of the top candidates, as the Limitations section notes.

\bibliography{custom,anthology,ref}

\appendix
\renewcommand{\topfraction}{0.95}
\renewcommand{\textfraction}{0.05}
\renewcommand{\floatpagefraction}{0.7}
\renewcommand{\dbltopfraction}{0.95}
\renewcommand{\dblfloatpagefraction}{0.7}
\setcounter{topnumber}{4}
\setcounter{dbltopnumber}{4}
\setcounter{totalnumber}{6}
\makeatletter
\renewenvironment{table}[1][]{\@float{table}[tp]}{\end@float}
\renewenvironment{table*}[1][]{\@dblfloat{table}[tp]}{\end@dblfloat}
\renewenvironment{figure}[1][]{\@float{figure}[tp]}{\end@float}
\setlength{\@fptop}{0pt}
\setlength{\@dblfptop}{0pt}
\setlength{\@fpsep}{14pt}
\setlength{\@dblfpsep}{14pt}
\makeatother

\section{DiscoRD in detail}
\label{app:discord}

This section lists the components of the main instance of DiscoRD and how
another method can supply its consensus estimate.

\paragraph{Predictors.}
SparseEval-MLP regresses the true score on the anchor answers. Besides it, the
main instance has one regression across benchmarks and, under each of the two
distances below, one consensus and one discordance retrieval predictor. Ridge
transfer predicts the score on a benchmark from the candidate's estimates on
the other benchmarks of the suite. It is a ridge regression fitted on past
models. Score-kNN and Response-kNN compute $\hat{y}^{\mathrm{con}}_c$ of
Equation~\ref{eq:retrieval} under the two distances, and Discordance
Score-kNN and Discordance Response-kNN compute $\hat{y}^{\mathrm{dis}}_c$ under
the same distances and weighting rule. Together with the two regressions, the
predictors of the first form are the consensus predictors, and those of the
second form are the discordance predictors.

\paragraph{Distances and weights.}
The score distance is the Euclidean distance between score profiles across the
benchmarks of the suite, with each benchmark standardised over the memory and
the candidate's profile given by its SparseEval-MLP estimates. The response distance is the Euclidean distance between the anchor answers of two models over all benchmarks of the suite. For binary answers, it is the square root of the number of anchor questions on which they answer differently. Each of the
$k$ nearest past models receives a weight proportional to the inverse of its
distance, and the weights are normalised to sum to one. Each predictor chooses
$k$ from $\{1, 5, 10, 25, 50\}$ by its mean absolute error on $\mathcal{V}$.

\paragraph{Fusion.}
For each benchmark, the weights $\alpha$ of Equation~\ref{eq:fusion}
minimise the mean absolute error on $\mathcal{V}$ over the simplex. They are
then smoothed towards equal weights,
\[
  \alpha' = (1-\lambda)\,\alpha + \frac{\lambda}{K},
  \qquad
  \lambda = \frac{K}{K + |\mathcal{V}|},
\]
where $K$ is the number of fused predictors. A small
validation set drives $\lambda$ towards one and falls back to equal weights,
while a large one keeps the fitted weights. The rule needs no tuning, and Table~\ref{tab:ladder} removes it. By
Lemma~\ref{lem:fusion}, the fused estimate is a convex combination of
consensus predictions plus the discordance of each discordance predictor times
its weight. This weight is the trust that DiscoRD places in that discordance.

\paragraph{Per ecosystem.}
Two details follow from how each ecosystem is built. On OLLB, Ridge transfer reads the estimates of SparseEval-MLP, which is fitted on the memory. Ridge transfer is therefore fitted on a further set of past models held out from the memory, and elsewhere on the memory itself. On DataDecide, where each benchmark is
evaluated on its own, Ridge transfer and both distances use that benchmark
alone.

\paragraph{Another method as the consensus estimate.}
In Section~\ref{sec:main}, a published method supplies the consensus estimate,
and DiscoRD fuses it with the two discordance predictors. The method's estimate
is then the only consensus predictor, and the fusion has $K = 3$ predictors.
The discordance predictors use the method's own anchor questions, and the score
distance uses the method's own estimates. The choice
of $k$, the weights, the fusion and the smoothing are the same as above.

\section{Proofs and the memory ceiling on real runs}
\label{app:proofs}

\subsection{Proofs}
\label{app:proof-steps}

This section proves the results of Section~\ref{sec:theory} in the notation of
Section~\ref{sec:method}. It first fixes the sampling model and three lemmas,
and then proves each result in turn.

\paragraph{Setting.}
The anchor set $\mathcal{A}$ is drawn uniformly without replacement from the
$N$ questions of a benchmark, and every benchmark we use has $A \le N/2$. With
fixed weights, the neighbours and their weights do not depend on the draw.
With weights chosen from the draw, they may depend on it in any way. For a
past model $j$ and a candidate $c$, write $d^{(j)}_q = r_{jq} - r_{cq}$. Its
mean over the $N$ questions is $y_j - y_c$, and its variance is
$s_{jc}^2 = \frac{1}{N} \sum_{q \in \mathcal{Q}} \bigl(d^{(j)}_q - (y_j - y_c)\bigr)^2$.
For weights $w_j(c)$, the weighted difference
$D_q = \sum_j w_j(c)\, d^{(j)}_q$ has mean $\sum_j w_j(c)\,(y_j - y_c)$, and
we write $s_{w,c}^2$ for its variance over the questions.

\begin{lemma}[Sampling without replacement]
\label{lem:srswor}
Let $x_1, \dots, x_N$ have mean $\mu$ and variance
$s^2 = \frac{1}{N} \sum_q (x_q - \mu)^2$, and let $\bar{x}_{\mathcal{A}}$ be
their mean over $\mathcal{A}$. Then $\mathbb{E}\,\bar{x}_{\mathcal{A}} = \mu$
and
\[
  \operatorname{Var} \bar{x}_{\mathcal{A}}
  = \frac{N-A}{N-1} \cdot \frac{s^2}{A} .
\]
\end{lemma}

This is the variance of a mean sampled without replacement, which also
governs the difference estimator of survey sampling
\citep{10.1214/16-STS589}.

\begin{lemma}[Bernstein inequality without replacement]
\label{lem:bernstein}
In the setting of Lemma~\ref{lem:srswor}, let every $x_q$ lie in an interval
of length $\ell$ and let $A \le N/2$. For every $\delta \in (0, 1]$, with
probability at least $1 - 2\delta$,
\[
  \bar{x}_{\mathcal{A}} - \mu
  \le s \sqrt{\frac{2 \log(1/\delta)}{A}}
  + \kappa\, \ell\, \frac{\log(1/\delta)}{A} ,
\]
where $\kappa \le 4/3 + \sqrt{1/2}$.
\end{lemma}

This is Corollary 3.6 of \citet{bardenet2015concentration}, a form of the
inequality of \citet{serfling1974probability}. We drop a finite-population
factor that is at most one.

\begin{lemma}[Fusion]
\label{lem:fusion}
For a discordance predictor $d$, let $\hat{y}^{\mathrm{con},(d)}_c$ be
consensus retrieval with the neighbours and weights of $d$, and let
$\Delta^{(d)}_c$ be its discordance. Then
$\hat{y}^{(d)}_c = \hat{y}^{\mathrm{con},(d)}_c + \Delta^{(d)}_c$, and for
weights $\alpha$ on the simplex the fused estimate takes the form of
Equation~\ref{eq:fusion}, with
$\hat{y}^{\mathrm{cons}}_c = \sum_{p \notin \mathcal{D}} \alpha_p\, \hat{y}^{(p)}_c + \sum_{d \in \mathcal{D}} \alpha_d\, \hat{y}^{\mathrm{con},(d)}_c$.
This holds whatever number of neighbours each predictor uses.
\end{lemma}

\begin{proof}
Substituting $\delta_j = y_j - g_j$ into Equation~\ref{eq:retrieval} and
using that the weights of $d$ sum to one gives the first identity. Inserting
it into the fused estimate and collecting the consensus terms gives the
second. The weights of $\hat{y}^{\mathrm{cons}}_c$ are the $\alpha_p$. They are
non-negative and sum to one, so $\hat{y}^{\mathrm{cons}}_c$ is a convex
combination of consensus predictions.
\end{proof}

\paragraph{Proposition~\ref{prop:ceiling}.}
The weights are non-negative and sum to one, so
$\hat{y}^{\mathrm{con}}_c = \sum_j w_j(c)\, y_j \le \sum_j w_j(c)\, y_{\max} = y_{\max}$,
with equality exactly when all weight sits on past models that score
$y_{\max}$. If $y_c > y_{\max}$, then
$y_c - \hat{y}^{\mathrm{con}}_c \ge y_c - y_{\max} > 0$. Otherwise the
bound $(y_c - y_{\max})_+ = 0$ holds trivially. The argument uses only the
weights and the scores of past models. It therefore holds for every anchor set
and every budget. At $A = N$ the anchor mean equals the true score, and
$\hat{y}^{\mathrm{con}}_c$ is still a convex combination of scores in the
memory. The map $y \mapsto (y - y_{\max})_+$ is non-decreasing, so the bound
is largest at $c^\ast$. For any other candidate $c$,
$\hat{y}^{\mathrm{con}}_{c^\ast} \le y_{\max}$, and subtracting
$\hat{y}^{\mathrm{con}}_c$ from both sides bounds the estimated lead of the
champion. The right-hand side contains $y_{\max}$ and the estimate for $c$,
and the true score of the champion enters nowhere.

\paragraph{Equation~\ref{eq:dis-error} and the upper bound of Proposition~\ref{prop:discordance}.}
Substitute $\hat{y}^{\mathrm{dis}}_c$ from Equation~\ref{eq:retrieval} and
use $\sum_j w_j(c) = 1$,
\[
  \begin{aligned}
    \hat{y}^{\mathrm{dis}}_c - y_c
    &= (g_c - y_c) + \sum_j w_j(c)\,\delta_j\\
    &= \sum_j w_j(c)\,(\delta_j - \delta_c),
  \end{aligned}
\]
which is Equation~\ref{eq:dis-error}. For each past model $j$,
\[
  \begin{aligned}
    \delta_j - \delta_c &= (y_j - y_c) - (g_j - g_c)\\
    &= (y_j - y_c) - \frac{1}{A}\sum_{q \in \mathcal{A}} d^{(j)}_q ,
  \end{aligned}
\]
the error of the anchor mean of $d^{(j)}$. Summing with the weights,
\[
  \hat{y}^{\mathrm{dis}}_c - y_c
  = \frac{1}{N} \sum_{q \in \mathcal{Q}} D_q
  - \frac{1}{A} \sum_{q \in \mathcal{A}} D_q .
\]
With fixed weights, Lemma~\ref{lem:srswor} applied to $D$ shows that this
error has mean zero and variance
\[
  \sigma_c^2 = \mathbb{E}\,(\hat{y}^{\mathrm{dis}}_c - y_c)^2
  = \frac{N-A}{(N-1)\,A}\; s_{w,c}^2 .
\]
Since $D$ is a weighted mean of the $d^{(j)}$, Minkowski's inequality gives
$s_{w,c} \le \sum_j w_j(c)\, s_{jc} = S_c$,
with equality when all weight sits on one past model. Jensen's inequality then
gives the bound,
\[
  \mathbb{E}\,\bigl|\hat{y}^{\mathrm{dis}}_c - y_c\bigr|
  \le \sigma_c
  \le \sqrt{\frac{N-A}{(N-1)\,A}}\; S_c ,
\]
and the exact variance is the form that Proposition~\ref{prop:trust} uses.
Since $S_c$ is a weighted mean of the $s_{jc}$, the weights move it only
between the smallest and the largest $s_{jc}$ among the neighbours, and the
smallest value the memory offers sets the best bound. Copying a past model
leaves this value unchanged, while new past models can lower it.

When the weights are chosen from the draw, the bound holds with high
probability. Let $L = \log(2|\mathcal{M}|/\eta)$. With probability at least
$1 - \eta$,
\[
  \bigl|\hat{y}^{\mathrm{dis}}_c - y_c\bigr|
  \;\le\; c_1\, S_c \sqrt{L/A} + c_2\, L/A ,
\]
with $c_1 = 2$ and $c_2 = 9$. To prove it, we bound every past model at once. For a
fixed $j$, the values $d^{(j)}_q$ lie in $[-1, 1]$, so
Lemma~\ref{lem:bernstein} with $\ell = 2$, applied to $d^{(j)}$ and to
$-d^{(j)}$, gives with probability at least $1 - 4\delta$
\[
  |\delta_j - \delta_c|
  \le s_{jc} \sqrt{\frac{2\log(1/\delta)}{A}}
  + 2\kappa\, \frac{\log(1/\delta)}{A} .
\]
We take $\delta = \eta / (4|\mathcal{M}|)$ and a union bound over the
$|\mathcal{M}|$ past models, and we use $\log(4|\mathcal{M}|/\eta) \le 2L$.
Then with probability at least $1 - \eta$, simultaneously for every
$j \in \mathcal{M}$,
$|\delta_j - \delta_c| \le 2\, s_{jc} \sqrt{L/A} + 9\, L/A$.
Since $|\hat{y}^{\mathrm{dis}}_c - y_c| \le \sum_j w_j(c)\,|\delta_j - \delta_c|$
for any weights that sum to one, the high-probability bound follows for weights chosen from the draw. This bound shows how the error scales with $A$ and the size of the memory.

For binary answers, $d^{(j)}_q$ takes the values $-1$, $0$ and $1$, and its
square marks the questions on which $j$ and $c$ disagree. The mean of this
square over the questions is the share of such questions, and $s_{jc}^2$ is
that share minus $(y_j - y_c)^2$. The response distance estimates the share
from the anchor questions.

\paragraph{The lower bound of Proposition~\ref{prop:rate}.}
Let $m = \lfloor N/(2A) \rfloor$, which is at least one since $A \le N/2$, and
at most $N/4$ since $A \ge 2$. Take any past model $j$. One side of $1/2$ holds at least half of the
questions for $j$, so $j$ has a set $\mathcal{B}$ of $m$ questions with
$r_{jq} \ge 1/2$ throughout or $r_{jq} < 1/2$ throughout. Candidate $c'$
answers every question as $j$ does. Candidate $c$ answers as $j$ does except
on $\mathcal{B}$, where it scores $0$ if $r_{jq} \ge 1/2$ and $1$ otherwise.
The two candidates answer alike on every other benchmark. On $\mathcal{B}$
the differences $d^{(j)}_q$ then share one sign and lie between $1/2$ and $1$
in size, and elsewhere they are zero. Hence $|y_c - y_{c'}| \ge m/(2N)$ and
$s_{jc'} = 0$. The mean of the squared differences lies between $m/(4N)$ and
$m/N$. By the Cauchy-Schwarz inequality, the squared mean of the differences
is at most $m/N$ times this, so $3m/(16N) \le s_{jc}^2 \le m/N$. Both
candidates therefore have $S_c \le S = s_{jc}$ at their nearest past model.
Since $N/(4A) \le m \le N/(2A)$, the closeness $S$ is of order $A^{-1/2}$. On the event $E$
that $\mathcal{A}$ misses $\mathcal{B}$, the two candidates give the same
anchor answers. Any estimate built from these answers and the memory then
takes the same value for both, and its two errors add up to at least
$m/(2N)$. Hence
$\max_{x \in \{c, c'\}} \mathbb{E}\,|\hat{y}_x - y_x| \ge P(E)\, m/(4N)$.
Each anchor question misses $\mathcal{B}$ with probability at least
$1 - m/(N-A+1)$ given the earlier ones. Since $m \le N/(2A)$ and
$N - A + 1 > N/2$, this is above $1 - 1/A$, so
$P(E) > (1 - 1/A)^A \ge 1/4$. On the other side,
$\sqrt{(N-A)/((N-1)A)}\; S \le \sqrt{m/(NA)}$. Since $m \ge N/(4A)$, the
ratio of the lower bound to this quantity is at least
$\frac{1}{16}\sqrt{mA/N} \ge \frac{1}{32}$. For binary answers the
differences on $\mathcal{B}$ are all $1$ or all $-1$, and the same steps
give $\frac{1}{16}$. With all weight on $j$,
discordance retrieval is exact for $c'$, and Proposition~\ref{prop:discordance}
bounds its expected error for $c$ by $\sqrt{(N-A)/((N-1)A)}\; S$, so it
attains the rate.

\paragraph{Proposition~\ref{prop:trust}.}
With fixed weights, $\hat{y}^{\mathrm{con}}_c$ does not depend on the draw, so
$b_c = \hat{y}^{\mathrm{con}}_c - y_c$ is a constant. Write
$e_c = \hat{y}^{\mathrm{dis}}_c - y_c$, which has mean zero and second moment
$\sigma_c^2$ by the proof above. Then
$\Delta_c = \hat{y}^{\mathrm{dis}}_c - \hat{y}^{\mathrm{con}}_c = e_c - b_c$,
and
$\hat{y}^{\mathrm{con}}_c + \beta\, \Delta_c - y_c = (1-\beta)\, b_c + \beta\, e_c$.
The cross term vanishes in expectation, so the expected squared error is
$(1-\beta)^2 b_c^2 + \beta^2 \sigma_c^2$. Its mean over the candidates is a
convex quadratic in $\beta$, with minimiser
$\beta^\ast = \overline{b^2} / (\overline{b^2} + \overline{\sigma^2})$ and
minimum
\[
  \frac{\overline{b^2}\;\overline{\sigma^2}}
       {\overline{b^2} + \overline{\sigma^2}}
  = (1 - \beta^\ast)\, \overline{b^2}
  = \beta^\ast\, \overline{\sigma^2} .
\]
The values $\beta = 0$ and $\beta = 1$ give consensus and discordance
retrieval, with errors $\overline{b^2}$ and $\overline{\sigma^2}$, so the
minimum is at most either of them.

Three remarks follow. A trust chosen for one candidate alone is
$b_c^2 / (b_c^2 + \sigma_c^2)$. Without fixed weights or a uniform draw, the
common trust that minimises the mean squared error is the least-squares slope
$\mathbb{E}[(y_c - \hat{y}^{\mathrm{con}}_c)\,\Delta_c] / \mathbb{E}[\Delta_c^2]$
of the consensus shortfall on the discordance, and under the draw it reduces
to $\beta^\ast$. Finally, $\sigma_c^2$ falls as $A$ grows while $b_c$ does not
depend on $A$, so $\beta^\ast$ rises with the budget and reaches one at $A = N$. It also
rises with closer neighbours, since
$\sigma_c^2 \le S_c^2\,(N-A)/((N-1)A)$, and when more candidates lie far above
the ceiling, since $|b_c| \ge y_c - y_{\max}$ for them.

\begin{corollary}[Budget threshold]
\label{cor:threshold}
Let a candidate lie above the ceiling by $h_c = y_c - y_{\max} > 0$. Under the
draw of Proposition~\ref{prop:discordance} with fixed weights, discordance
retrieval has the smaller expected absolute error once
\[
  A > \frac{N}{1 + (N-1)\, h_c^2 / S_c^2} \approx \frac{S_c^2}{h_c^2} .
\]
Beyond this budget, the trust that minimises the squared error of this
candidate exceeds one half.
\end{corollary}

\begin{proof}
Proposition~\ref{prop:ceiling} bounds the consensus error from below by $h_c$
for every draw, and Proposition~\ref{prop:discordance} bounds the expected
discordance error by $\sqrt{(N-A)/((N-1)A)}\; S_c$. The second is smaller once
$(N-A)\, S_c^2 < (N-1)\, A\, h_c^2$, which rearranges to the stated threshold.
As $N$ grows, the right-hand side approaches $S_c^2 / h_c^2$. Beyond the
threshold, $\sigma_c^2 \le (N-A)\, S_c^2 / ((N-1)A) < h_c^2 \le b_c^2$, so
$b_c^2 / (b_c^2 + \sigma_c^2) > 1/2$.
\end{proof}

\paragraph{Proposition~\ref{prop:selection}.}
Since $\hat{y}_{\hat{c}} \ge \hat{y}_{c^\ast}$,
\[
  \begin{aligned}
    y_{c^\ast} - y_{\hat{c}}
    &= (y_{c^\ast} - \hat{y}_{c^\ast})
     + (\hat{y}_{c^\ast} - \hat{y}_{\hat{c}})
     + (\hat{y}_{\hat{c}} - y_{\hat{c}})\\
    &\le |\hat{y}_{c^\ast} - y_{c^\ast}| + |\hat{y}_{\hat{c}} - y_{\hat{c}}| .
  \end{aligned}
\]
In the mean absolute error over the $n$ candidates, each of these errors has
weight $1/n$. For discordance retrieval with weights chosen from the draw, let
$L_n = \log(2n|\mathcal{M}|/\eta)$. Apply the high-probability bound of
Proposition~\ref{prop:discordance} to every candidate with $\eta/n$ in place
of $\eta$, and take a union bound over the candidates. With probability at
least $1 - \eta$, every candidate then has
$|\hat{y}^{\mathrm{dis}}_c - y_c| \le c_1 S_c \sqrt{L_n/A} + c_2 L_n/A$, so
the regret is at most $2\max_c \bigl(c_1 S_c \sqrt{L_n/A} + c_2 L_n/A\bigr)$.

\paragraph{Two special cases.}
The upper block of Table~\ref{tab:ladder} applies discordance retrieval to the
whole memory and to the candidate's stratum of anchor means. The global
correction puts equal weights on all past models, and a stratified correction
puts equal weights on the past models whose anchor mean falls in the
candidate's stratum. Both are discordance retrieval in the sense of
Equation~\ref{eq:retrieval}, so Equation~\ref{eq:dis-error} and
Proposition~\ref{prop:discordance} hold for them, with $S_c$ taken over their
own neighbourhoods. The stratum depends on the anchor answers, so its weights
are chosen from the draw.

\subsection{The memory ceiling on real runs}
\label{app:ceiling}

Figure~\ref{fig:ceiling} checks Proposition~\ref{prop:ceiling} on OLLB, and
Table~\ref{tab:appendix-ceiling} repeats the check on WILD and DataDecide with
the same definitions. In each cell the ceiling is the highest true score in
the memory, and the table looks at the candidates above it. Their
underestimation splits into the gap from the ceiling up to the true score and
the shortfall of the estimate below the ceiling. Under each distance, the table
compares the consensus and the discordance retrieval predictor of the main
instance.

No estimate of consensus retrieval exceeds the ceiling in any ecosystem, out of 535,680,
204,750 and 145,800 estimates per predictor on OLLB, WILD and DataDecide. For
the candidates above the ceiling, the shortfall of the consensus predictors
adds 2.9 to 6.2 percentage points to the gap. The discordance predictors fall
short by less than their consensus partners in every ecosystem. On WILD and
DataDecide the median estimate of Discordance Score-kNN passes the ceiling.

The gap is a property of the memory, and no estimate of consensus retrieval can close it.
The shortfall shows how much further the pull towards the memory reaches on
real runs. Discordance retrieval has no such floor, since its error does not
involve the ceiling (Equation~\ref{eq:dis-error}).

\begin{table}[t]
  \centering
  \footnotesize\setlength{\tabcolsep}{3.5pt}
  \begin{tabular}{@{}lrrr@{}}
    \toprule
     & OLLB & WILD & DataDecide \\
    \midrule
    Gap to the ceiling & 1.26 & 1.19 & 0.84 \\
    \midrule
    \multicolumn{4}{@{}l}{\textit{Shortfall below the ceiling, consensus predictors}} \\
    Score-kNN & 6.21 & 5.00 & 2.88 \\
    Response-kNN & 5.25 & 5.45 & 3.02 \\
    \multicolumn{4}{@{}l}{\textit{Shortfall below the ceiling, discordance predictors}} \\
    Discordance Score-kNN & 0.22 & $-$1.56 & $-$0.62 \\
    Discordance Response-kNN & 0.08 & 0.73 & 1.84 \\
    \bottomrule
  \end{tabular}
  \caption{\textbf{The memory ceiling in three ecosystems.} For candidates above the ceiling, the gap from the ceiling to their true score and how far each predictor's estimates fall below the ceiling, as medians in percentage points. Negative values pass the ceiling.}
  \label{tab:appendix-ceiling}
\end{table}

\section{Experimental setup in detail}
\label{app:setup}

\subsection{Data and splits}
\label{app:data}

\paragraph{Splits.}
OLLB-150 and OLLB-708 use the six benchmarks of the second version of the
leaderboard. They share a memory of 640 past models, a validation set of 150
models and a further 150 models that fit Ridge transfer. OLLB-150 takes 150
held-out models as candidates, and OLLB-708 takes the 708 models uploaded
after every past model. OLLB-temporal splits the first version at 1 April
2024. Its memory holds 2,585 earlier models and its validation set 300. A
further 300 models fit Ridge transfer, and its 630 candidates came later.
OLLB-4155 holds 4,155 past models of the first version, with 300 models each
for validation and candidates, and Figure~\ref{fig:scaling}b subsamples its
memory. WILD holds 65 production models on 27 benchmarks, and we use the 24
benchmarks with at least 500 questions. Its outer folds hold out one
organisation at a time, and its inner folds split the other organisations
into memory and validation set. DataDecide splits its training runs by
pretraining data mix. Its memory holds the final checkpoint of each run, a
sample of checkpoints of each run or every checkpoint, and
Table~\ref{tab:cross-ecosystem} averages over the three. AlpacaEval splits
its models at random, 60\% into the memory and 20\% each into the validation
set and the candidates. Table~\ref{tab:appendix-scale} gives the size of every
setting.

\paragraph{Data and licences.}
The four collections release the per-question scores of public models. WILD
is released under Apache-2.0, DataDecide under ODC-BY and AlpacaEval under
CC BY-NC 4.0. The Open LLM Leaderboard publishes its records on the Hugging
Face Hub. We use only these scores, for research and in line with these
terms. The methods read no question text and no personal information. All
benchmarks are in English, and
Tables~\ref{tab:appendix-pertask-ollb} and~\ref{tab:appendix-pertask-wild}
name them.

\begin{table*}[t]
  \centering
  \footnotesize\setlength{\tabcolsep}{6pt}
  \begin{tabular*}{\textwidth}{@{\extracolsep{\fill}}lrrrrr@{}}
    \toprule
    Setting & Benchmarks & Questions & Memory & Validation & Candidates \\
    \midrule
    OLLB-150 & 6 & 756--12,032 & 640 & 150 & 150 \\
    OLLB-708 & 6 & 756--12,032 & 640 & 150 & 708 \\
    OLLB-temporal & 6 & 817--14,042 & 2,585 & 300 & 630 \\
    OLLB-4155 & 6 & 817--14,042 & 4,155 & 300 & 300 \\
    WILD & 24 & 541--13,869 & 33--56 & 7--15 & 1--17 \\
    DataDecide & 9 & 500--10,042 & 135--3,964 & 45 & 45 \\
    AlpacaEval & 1 & 790 & 130 & 44 & 44 \\
    \bottomrule
  \end{tabular*}
  \caption{\textbf{Size of each setting.} Questions per benchmark, and the numbers of past models in the memory, models in the validation set and candidates. WILD ranges over its folds and DataDecide over its three memories.}
  \label{tab:appendix-scale}
\end{table*}

\subsection{Baselines}
\label{app:baselines}

\paragraph{Sources.}
Of the five item response estimators, the three of tinyBenchmarks come from
\citet{pmlr-v235-maia-polo24a}. IRSL-CAT-1PL comes from
\citet{truong2026itemresponsescalinglaws}, and Nested-MIRT-VOpt from
\citet{krumdick2026costefficientestimationgeneralabilities}. SparseEval-MLP and
SparseEval-Linear come from \citet{zhang2026sparseeval}, and mRMR+KRR and
Random+KRR from \citet{bowyer2026efficientbenchmarkingjustfeature}. BenchPress,
which completes the score matrix, comes from
\citet{zeng2026dontneedruneval}. The anchor mean and AIPW, which corrects it
with a fitted model, come from \citet{zhang2026benchmarkpredictionfewerdata}.

\paragraph{Anchor questions.}
Within a run, every method that does not choose its own questions answers
the same anchor questions. On OLLB these are chosen as in SparseEval, and
elsewhere they are drawn uniformly at random. mRMR+KRR, IRSL-CAT-1PL and
Nested-MIRT-VOpt choose their own questions in every ecosystem, and
tinyBenchmarks chooses its own outside OLLB. Every method answers $A$ questions on
each benchmark and reads the same memory and validation set. A choice inside a
method, such as the mixing weight of tinyBenchmarks-gpIRT, is made on the
validation set. Table~\ref{tab:appendix-baselines} lists what each baseline
fits on the memory and which questions it answers.

tinyBenchmarks-IRT averages the anchor answers with weights. On the shared
anchor questions of OLLB it therefore nearly coincides with the anchor mean.
AlpacaEval scores are not binary, and the six baselines with an item model
read them as soft labels.

\begin{table*}[t]
  \centering
  \footnotesize\setlength{\tabcolsep}{4pt}
  \begin{tabular*}{\textwidth}{@{\extracolsep{\fill}}lll@{}}
    \toprule
    Method & Fitted on the memory & Questions it answers \\
    \midrule
    Anchor mean & nothing & shared \\
    AIPW & IRT item model & shared \\
    tinyBenchmarks-IRT & IRT item model & shared on OLLB, own elsewhere \\
    tinyBenchmarks-pIRT & IRT item model & shared on OLLB, own elsewhere \\
    tinyBenchmarks-gpIRT & IRT item model & shared on OLLB, own elsewhere \\
    IRSL-CAT-1PL & IRT item model & adaptive for each candidate \\
    Nested-MIRT-VOpt & nested MIRT model & own selection \\
    SparseEval-MLP & neural regression & shared \\
    SparseEval-Linear & linear regression & shared \\
    mRMR+KRR & kernel ridge regression & own selection \\
    Random+KRR & kernel ridge regression & shared \\
    BenchPress & low-rank matrix completion & shared \\
    \bottomrule
  \end{tabular*}
  \caption{\textbf{Setup of each baseline.} The model it fits on the memory and the questions it answers. Shared questions are the anchor questions of the run.}
  \label{tab:appendix-baselines}
\end{table*}

\subsection{Metrics}
\label{app:metrics}

We compute 31 metrics in seven groups (Table~\ref{tab:appendix-metrics}).
Each metric is computed on the candidates of one cell, and a cell is one
benchmark in one run. On WILD, MAE and RMSE are averaged over the 17 folds of a cell, and the other metrics are computed on the 65 candidates pooled over the folds. The metrics are then averaged over the cells of a setting. Ties among the estimates are broken at random in
expectation. A metric over the top $k$ is left out when a cell has fewer than
$k$ candidates. The top-20 Spearman of the body is Spearman@20 in the table.

\begin{table*}[t]
  \centering
  \footnotesize\setlength{\tabcolsep}{4pt}
  \begin{tabular}{@{}>{\raggedright\arraybackslash}p{3.2cm}>{\raggedright\arraybackslash}p{4.4cm}>{\raggedright\arraybackslash}p{7.7cm}@{}}
    \toprule
    Group & Metrics & What it measures \\
    \midrule
    Estimation error & MAE, RMSE & difference between the estimated and true scores \\
    Whole ranking & Spearman $\rho$, Kendall $\tau$ & agreement of the estimated and true rankings of all candidates \\
    Order within the top $k$ & Spearman@$k$, Kendall@$k$, $k$ = 5, 10, 20, 50 & the same agreement among the $k$ candidates with the highest true scores \\
    Top-$k$ recovery & Recall@$k$, $k$ = 1, 3, 5, 10, 20, 50 & share of the true top $k$ among the $k$ highest estimates \\
    Position-weighted ranking & NDCG@$k$, $k$ = 5, 10, 20 & NDCG of the estimated order, with the true scores rescaled to [0, 1] as relevance \\
    Finding the best model & Hit@$k$, $k$ = 1, 3, 5, 10, and MRR & whether the champion is among the $k$ highest estimates, and the reciprocal of its estimated rank \\
    Cost of the pick & regret@$k$, $k$ = 1, 3, 5, 10, 20 & true score of the champion minus the best true score among the $k$ highest estimates, in percentage points \\
    \bottomrule
  \end{tabular}
  \caption{\textbf{The 31 metrics in seven groups.} Each metric is computed on the candidates of a cell and averaged over the cells of a setting.}
  \label{tab:appendix-metrics}
\end{table*}

\subsection{Runs, tests and runtime}
\label{app:runtime}

\paragraph{Runs and tests.}
Each setting has 30 runs, three random seeds with ten draws of anchor
questions per seed. The seeds also fix the split of models on OLLB, WILD and
AlpacaEval, while DataDecide keeps one split. The validation set only chooses
the number of neighbours and the fusion weights, and every metric is computed
on the candidates alone. Paired comparisons use the two-sided Wilcoxon
signed-rank test over the cells of a setting, with Holm correction within each
metric and setting. Intervals in the figures are bootstrap 95\% intervals.

\paragraph{Runtime and compute.}
On one CPU thread, the predictors and the fusion of DiscoRD add about 0.15
seconds per benchmark and run to the fit of its estimator. The experiments ran on CPU nodes with Intel Xeon Platinum 8558
processors, and part of the SparseEval-MLP fits ran on one NVIDIA H200 GPU.
No step needs a GPU. The code uses Python 3.10 with NumPy 2.2, SciPy 1.15,
scikit-learn 1.7 and PyTorch 2.

\section{Main results in detail}
\label{app:main-detail}

\subsection{Estimation and selection in four ecosystems}
\label{app:full}

Table~\ref{tab:cross-ecosystem} averages each metric over the cells of a
setting (Appendix~\ref{app:metrics}). Figure~\ref{fig:hero} ranks the thirteen methods on one metric of
each group in each of the eleven settings of OLLB, WILD and DataDecide and
averages the ranks.

DiscoRD has the lowest or second-lowest MAE in every setting, including DataDecide and AlpacaEval, where it reads one benchmark at a time. It has the lowest MAE in every setting that keeps the candidates' organisations out of the memory, on OLLB-150, OLLB-temporal and WILD. No baseline is
significantly more accurate than DiscoRD in any setting
(Tables~\ref{tab:appendix-sig} and~\ref{tab:appendix-alpaca}). DiscoRD is
also more accurate than its own estimator in all thirteen settings. Across the
31 metrics it ranks first or second on every one
(Table~\ref{tab:appendix-ranks}), while the strongest baseline changes from
one group to the next. Split by benchmark and budget, it has the lowest error in most
cells
(Tables~\ref{tab:appendix-pertask-ollb} and~\ref{tab:appendix-pertask-wild}).

The lead holds under both rulers, for memories of a few dozen to thousands
of past models and for binary and judge scores.

\begin{table*}[t]
  \centering
  \footnotesize\setlength{\tabcolsep}{2.8pt}
  \begin{tabular}{@{}lrrrrrrrrrrr@{}}
    \toprule
    \multirow{2}{*}{Baseline} & \multicolumn{2}{c}{OLLB-150} & \multicolumn{2}{c}{OLLB-708} & \multicolumn{2}{c}{\makebox[0pt]{OLLB-temporal}} & \multicolumn{3}{c}{WILD} & \multicolumn{2}{c}{\makebox[0pt]{DataDecide}} \\
    \cmidrule(lr){2-3}\cmidrule(lr){4-5}\cmidrule(lr){6-7}\cmidrule(lr){8-10}\cmidrule(lr){11-12}
    \hfill $A{=}$ & 20 & 100 & 20 & 100 & 20 & 100 & 10 & 20 & 50 & 20 & 100 \\
    \midrule
    \multicolumn{12}{@{}l}{\textit{MAE}} \\
    AIPW & $<$0.001 & $<$0.001 & $<$0.001 & $<$0.001 & $<$0.001 & $<$0.001 & $<$0.001 & $<$0.001 & $<$0.001 & $<$0.001 & $<$0.001 \\
    Anchor mean & $<$0.001 & $<$0.001 & $<$0.001 & $<$0.001 & $<$0.001 & $<$0.001 & $<$0.001 & $<$0.001 & $<$0.001 & $<$0.001 & $<$0.001 \\
    BenchPress & $<$0.001 & $<$0.001 & $<$0.001 & $<$0.001 & $<$0.001 & $<$0.001 & $<$0.001 & $<$0.001 & $<$0.001 & $<$0.001 & $<$0.001 \\
    IRSL-CAT-1PL & $<$0.001 & $<$0.001 & $<$0.001 & $<$0.001 & $<$0.001 & $<$0.001 & $<$0.001 & $<$0.001 & $<$0.001 & $<$0.001 & $<$0.001 \\
    mRMR+KRR & $<$0.001 & $<$0.001 & $<$0.001 & $<$0.001 & $<$0.001 & $<$0.001 & $<$0.001 & $<$0.001 & $<$0.001 & $<$0.001 & $<$0.001 \\
    Random+KRR & $<$0.001 & $<$0.001 & 0.002 & 0.913 & $<$0.001 & $<$0.001 & $<$0.001 & $<$0.001 & $<$0.001 & $<$0.001 & $<$0.001 \\
    Nested-MIRT-VOpt & $<$0.001 & $<$0.001 & $<$0.001 & $<$0.001 & $<$0.001 & $<$0.001 & $<$0.001 & $<$0.001 & $<$0.001 & $<$0.001 & $<$0.001 \\
    SparseEval-MLP & $<$0.001 & $<$0.001 & $<$0.001 & $<$0.001 & $<$0.001 & $<$0.001 & $<$0.001 & $<$0.001 & $<$0.001 & $<$0.001 & $<$0.001 \\
    SparseEval-Linear & $<$0.001 & $<$0.001 & $<$0.001 & $<$0.001 & $<$0.001 & $<$0.001 & $<$0.001 & $<$0.001 & $<$0.001 & $<$0.001 & $<$0.001 \\
    tinyBenchmarks-IRT & $<$0.001 & $<$0.001 & $<$0.001 & $<$0.001 & $<$0.001 & $<$0.001 & $<$0.001 & $<$0.001 & $<$0.001 & $<$0.001 & $<$0.001 \\
    tinyBenchmarks-pIRT & $<$0.001 & $<$0.001 & $<$0.001 & $<$0.001 & $<$0.001 & $<$0.001 & $<$0.001 & $<$0.001 & $<$0.001 & $<$0.001 & $<$0.001 \\
    tinyBenchmarks-gpIRT & $<$0.001 & $<$0.001 & $<$0.001 & $<$0.001 & $<$0.001 & $<$0.001 & $<$0.001 & $<$0.001 & $<$0.001 & $<$0.001 & $<$0.001 \\
    \midrule
    \multicolumn{12}{@{}l}{\textit{Recall@10}} \\
    AIPW & $<$0.001 & $<$0.001 & $<$0.001 & $<$0.001 & $<$0.001 & $<$0.001 & $<$0.001 & $<$0.001 & $<$0.001 & $<$0.001 & $<$0.001 \\
    Anchor mean & $<$0.001 & $<$0.001 & $<$0.001 & $<$0.001 & $<$0.001 & $<$0.001 & $<$0.001 & $<$0.001 & $<$0.001 & $<$0.001 & $<$0.001 \\
    BenchPress & $<$0.001 & $<$0.001 & $<$0.001 & $<$0.001 & $<$0.001 & $<$0.001 & $<$0.001 & $<$0.001 & $<$0.001 & $<$0.001 & $<$0.001 \\
    IRSL-CAT-1PL & $<$0.001 & $<$0.001 & $<$0.001 & 0.780 & 0.256 & 0.137 & $<$0.001 & $<$0.001 & 0.064 & $<$0.001 & 0.002 \\
    mRMR+KRR & $<$0.001 & $<$0.001 & $<$0.001 & $<$0.001 & $<$0.001 & $<$0.001 & $<$0.001 & $<$0.001 & $<$0.001 & $<$0.001 & $<$0.001 \\
    Random+KRR & 0.004 & 0.914 & $<$0.001 & $<$0.001 & $<$0.001 & 0.070 & $<$0.001 & $<$0.001 & $<$0.001 & 0.996 & 0.607 \\
    Nested-MIRT-VOpt & $<$0.001 & $<$0.001 & $<$0.001 & $<$0.001 & $<$0.001 & $<$0.001 & $<$0.001 & $<$0.001 & 0.006 & $<$0.001$^{\dagger}$ & 0.004$^{\dagger}$ \\
    SparseEval-MLP & $<$0.001 & 0.045 & $<$0.001 & $<$0.001 & $<$0.001 & 0.033 & $<$0.001 & $<$0.001 & $<$0.001 & 1.000 & $<$0.001 \\
    SparseEval-Linear & $<$0.001 & 0.047 & $<$0.001 & $<$0.001 & $<$0.001 & $<$0.001 & $<$0.001 & $<$0.001 & $<$0.001 & 0.637 & 0.113 \\
    tinyBenchmarks-IRT & $<$0.001 & $<$0.001 & $<$0.001 & $<$0.001 & $<$0.001 & $<$0.001 & $<$0.001 & $<$0.001 & $<$0.001 & $<$0.001 & $<$0.001 \\
    tinyBenchmarks-pIRT & $<$0.001 & $<$0.001 & $<$0.001 & $<$0.001 & $<$0.001 & 0.002 & $<$0.001 & $<$0.001 & $<$0.001 & $<$0.001 & $<$0.001 \\
    tinyBenchmarks-gpIRT & $<$0.001 & $<$0.001 & $<$0.001 & $<$0.001 & $<$0.001 & 0.002 & $<$0.001 & $<$0.001 & $<$0.001 & $<$0.001 & $<$0.001 \\
    \bottomrule
  \end{tabular}
  \caption{\textbf{Significance of the differences in Table~\ref{tab:cross-ecosystem}.} $p$-values of two-sided Wilcoxon signed-rank tests between DiscoRD and each baseline in the eleven settings of OLLB, WILD and DataDecide, paired over the cells of a setting and Holm-corrected within each setting and metric. Values below 0.05 favour DiscoRD, except where marked $\dagger$.}
  \label{tab:appendix-sig}
\end{table*}

\begin{table*}[t]
  \centering
  \footnotesize\setlength{\tabcolsep}{4.2pt}
  \begin{tabular*}{\textwidth}{@{\extracolsep{\fill}}lrrrrrrr@{}}
    \toprule
    Method & $A{=}5$ & 10 & 20 & 40 & 60 & 80 & 100 \\
    \midrule
    AIPW$^\dagger$ & 8.34 & 6.03 & 4.23 & 2.95 & 2.46 & 2.08 & 1.83 \\
    Anchor mean & 11.37 & 7.56 & 5.42 & 3.59 & 3.01 & 2.56 & 2.24 \\
    BenchPress & 11.23 & 7.96 & 5.38 & 3.61 & 2.95 & 2.55 & 2.24 \\
    IRSL-CAT-1PL$^\dagger$ & 9.10 & 7.20 & 6.06 & 5.66 & 5.07 & 4.81 & 4.48 \\
    mRMR+KRR & 7.29 & 5.87 & 3.81 & 2.80 & \textbf{2.26} & 2.08 & 2.00 \\
    Random+KRR & 6.78 & 5.42 & 3.85 & 2.77 & 2.37 & 2.06 & 1.80 \\
    Nested-MIRT-VOpt$^\dagger$ & 7.76 & 6.22 & 4.79 & 3.69 & 2.77 & 2.44 & 2.24 \\
    SparseEval-MLP & 6.73 & 5.67 & 4.26 & 3.42 & 3.04 & 2.89 & 2.70 \\
    SparseEval-Linear & 6.74 & 5.33 & \underline{3.76} & \textbf{2.69} & \underline{2.33} & \textbf{2.00} & \textbf{1.76} \\
    tinyBenchmarks-IRT$^\dagger$ & 12.51 & 10.04 & 8.31 & 6.35 & 5.04 & 4.70 & 3.70 \\
    tinyBenchmarks-pIRT$^\dagger$ & 7.37 & \textbf{5.00} & 4.48 & 3.35 & 3.17 & 2.75 & 2.48 \\
    tinyBenchmarks-gpIRT$^\dagger$ & \textbf{6.31} & \underline{5.19} & 4.48 & 3.44 & 3.05 & 2.57 & 2.25 \\
    \midrule
    DiscoRD & \underline{6.39} & 5.21 & \textbf{3.69} & \underline{2.71} & \textbf{2.26} & \underline{2.01} & \underline{1.77} \\
    \bottomrule
  \end{tabular*}
  \caption{\textbf{MAE (\%) on AlpacaEval at seven budgets.} No method is significantly more accurate than DiscoRD at any budget. $^\dagger$ marks a baseline that reads the judge scores as soft labels. Best in bold, second best underlined.}
  \label{tab:appendix-alpaca}
\end{table*}

\begin{table*}[t]
  \centering
  \footnotesize\setlength{\tabcolsep}{2pt}
  \begin{tabular*}{\textwidth}{@{}l@{\extracolsep{\fill}}cccccccccccc@{}}
    \toprule
    \multirow{3}{*}{Method} & \multicolumn{2}{c}{Estimation error} & \multicolumn{2}{c}{Whole ranking} & \multicolumn{8}{c}{\makebox[0pt]{Order within the top $k$}} \\
    \cmidrule(lr){2-3}\cmidrule(lr){4-5}\cmidrule(lr){6-13}
     & \multirow{2}{*}{MAE} & \multirow{2}{*}{RMSE} & \multirow{2}{*}{Spearman $\rho$} & \multirow{2}{*}{Kendall $\tau$} & \multicolumn{4}{c}{Spearman} & \multicolumn{4}{c}{Kendall} \\
    \cmidrule(lr){6-9}\cmidrule(lr){10-13}
     &  &  &  &  & @5 & @10 & @20 & @50 & @5 & @10 & @20 & @50 \\
    \midrule
    \textit{settings} & 11 & 11 & 11 & 11 & 11 & 11 & 11 & 11 & 11 & 11 & 11 & 11 \\
    \midrule
    AIPW & 8.5 & 8.3 & 8.5 & 8.5 & 6.6 & 6.2 & 7.0 & 7.8 & 6.5 & 6.2 & 7.1 & 7.7 \\
    Anchor mean & 11.4 & 11.4 & 8.8 & 7.6 & 5.7 & 5.9 & 6.7 & 7.9 & 5.2 & 5.4 & 5.5 & 7.1 \\
    BenchPress & 9.1 & 8.7 & 8.9 & 9.2 & 7.0 & 8.1 & 9.5 & 9.4 & 6.8 & 8.1 & 9.5 & 9.4 \\
    IRSL-CAT-1PL & 8.9 & 9.0 & 10.2 & 8.6 & \textbf{2.7} & \textbf{2.9} & \underline{4.0} & 6.0 & \textbf{3.5} & \textbf{3.3} & \underline{4.2} & 5.5 \\
    mRMR+KRR & 6.5 & 6.7 & 8.7 & 10.4 & 10.0 & 10.2 & 8.0 & 8.1 & 10.3 & 10.0 & 8.3 & 8.9 \\
    Random+KRR & \underline{1.9} & \textbf{1.5} & \underline{2.2} & \underline{2.2} & 7.5 & 7.4 & 6.3 & \underline{4.2} & 7.5 & 7.2 & 6.8 & \underline{4.0} \\
    Nested-MIRT-VOpt & 6.0 & 6.5 & 6.5 & 6.7 & 8.5 & 6.7 & 7.5 & 8.1 & 8.8 & 6.6 & 7.1 & 8.2 \\
    SparseEval-MLP & 5.2 & 5.4 & 5.9 & 5.8 & 8.2 & 8.9 & 9.1 & 7.6 & 8.4 & 8.7 & 9.2 & 7.6 \\
    SparseEval-Linear & 3.8 & 3.5 & 4.5 & 4.6 & 9.6 & 9.3 & 8.1 & 6.8 & 9.6 & 9.4 & 8.5 & 6.7 \\
    tinyBenchmarks-IRT & 12.9 & 12.9 & 9.6 & 8.7 & 5.6 & 7.0 & 8.0 & 8.6 & \underline{4.9} & 6.4 & 7.2 & 8.2 \\
    tinyBenchmarks-pIRT & 8.2 & 8.0 & 7.7 & 8.5 & 7.2 & 6.6 & 7.0 & 7.5 & 7.3 & 7.2 & 7.5 & 8.1 \\
    tinyBenchmarks-gpIRT & 7.5 & 7.5 & 8.4 & 8.9 & 7.5 & 7.2 & 7.0 & 7.8 & 7.4 & 7.8 & 7.5 & 8.2 \\
    \midrule
    DiscoRD & \textbf{1.1} & \underline{1.6} & \textbf{1.1} & \textbf{1.2} & \underline{4.9} & \underline{4.6} & \textbf{2.7} & \textbf{1.2} & \underline{4.9} & \underline{4.8} & \textbf{2.6} & \textbf{1.3} \\
    \bottomrule
  \end{tabular*}
  \par\vspace{6pt}
  \begin{tabular*}{\textwidth}{@{}l@{\extracolsep{\fill}}ccccccccc@{}}
    \toprule
    \multirow{3}{*}{Method} & \multicolumn{6}{c}{\makebox[0pt]{Top-$k$ recovery}} & \multicolumn{3}{c}{\makebox[0pt]{Position-weighted ranking}} \\
    \cmidrule(lr){2-7}\cmidrule(lr){8-10}
     & \multicolumn{6}{c}{Recall} & \multicolumn{3}{c}{NDCG} \\
    \cmidrule(lr){2-7}\cmidrule(lr){8-10}
     & @1 & @3 & @5 & @10 & @20 & @50 & @5 & @10 & @20 \\
    \midrule
    \textit{settings} & 11 & 11 & 11 & 11 & 11 & 9 & 11 & 11 & 11 \\
    \midrule
    AIPW & 5.3 & 5.7 & 6.1 & 7.5 & 8.4 & 6.9 & 5.6 & 5.7 & 6.3 \\
    Anchor mean & 6.1 & 6.4 & 7.3 & 8.7 & 9.5 & 8.8 & 6.3 & 7.0 & 7.8 \\
    BenchPress & 8.5 & 9.4 & 10.2 & 10.2 & 9.1 & 8.7 & 9.5 & 9.7 & 9.6 \\
    IRSL-CAT-1PL & \underline{4.6} & \underline{4.8} & \underline{4.0} & 5.7 & 7.1 & 8.4 & 8.4 & 9.0 & 9.7 \\
    mRMR+KRR & 10.5 & 9.5 & 9.7 & 8.7 & 8.5 & 10.9 & 9.3 & 8.5 & 8.4 \\
    Random+KRR & 6.3 & 6.1 & 6.3 & \underline{4.9} & \underline{3.1} & \underline{2.0} & \underline{5.2} & \underline{4.6} & \underline{2.8} \\
    Nested-MIRT-VOpt & 10.6 & 9.5 & 8.3 & 7.5 & 6.6 & 8.8 & 8.6 & 8.0 & 7.5 \\
    SparseEval-MLP & 8.8 & 7.5 & 7.9 & 7.0 & 6.4 & 6.3 & 8.0 & 8.1 & 7.4 \\
    SparseEval-Linear & 8.6 & 8.6 & 8.8 & 6.9 & 5.6 & 4.4 & 7.5 & 7.2 & 6.4 \\
    tinyBenchmarks-IRT & 5.5 & 7.4 & 8.2 & 9.0 & 10.1 & 9.8 & 8.5 & 8.8 & 9.0 \\
    tinyBenchmarks-pIRT & 5.5 & 7.0 & 6.1 & 6.8 & 7.5 & 7.2 & 5.7 & 6.1 & 7.1 \\
    tinyBenchmarks-gpIRT & 6.1 & 7.1 & 6.3 & 6.7 & 7.9 & 7.3 & 6.8 & 6.6 & 7.8 \\
    \midrule
    DiscoRD & \textbf{4.4} & \textbf{2.2} & \textbf{1.9} & \textbf{1.3} & \textbf{1.3} & \textbf{1.6} & \textbf{1.7} & \textbf{1.6} & \textbf{1.2} \\
    \bottomrule
  \end{tabular*}
  \par\vspace{6pt}
  \begin{tabular*}{\textwidth}{@{}l@{\extracolsep{\fill}}cccccccccc@{}}
    \toprule
    \multirow{3}{*}{Method} & \multicolumn{5}{c}{\makebox[0pt]{Finding the best model}} & \multicolumn{5}{c}{\makebox[0pt]{Cost of the pick}} \\
    \cmidrule(lr){2-6}\cmidrule(lr){7-11}
     & \multicolumn{4}{c}{Hit} & \multirow{2}{*}{MRR} & \multicolumn{5}{c}{regret} \\
    \cmidrule(lr){2-5}\cmidrule(lr){7-11}
     & @1 & @3 & @5 & @10 &  & @1 & @3 & @5 & @10 & @20 \\
    \midrule
    \textit{settings} & 11 & 11 & 11 & 11 & 11 & 11 & 11 & 11 & 11 & 11 \\
    \midrule
    AIPW & 4.5 & 5.0 & 5.4 & 6.4 & 4.4 & \underline{4.8} & \underline{5.4} & 5.5 & 6.3 & 5.8 \\
    Anchor mean & 8.6 & 7.9 & 7.3 & 7.2 & 6.9 & 5.9 & 6.0 & 6.5 & 6.5 & 7.0 \\
    BenchPress & 7.5 & 9.3 & 9.5 & 9.7 & 8.9 & 9.0 & 9.3 & 8.9 & 9.3 & 9.5 \\
    IRSL-CAT-1PL & \textbf{3.4} & \underline{3.6} & \underline{3.7} & \textbf{3.0} & \textbf{3.4} & 7.9 & \underline{5.4} & \underline{5.0} & \underline{4.1} & \textbf{4.3} \\
    mRMR+KRR & 10.2 & 9.0 & 8.7 & 9.1 & 10.4 & 9.9 & 9.4 & 9.0 & 8.6 & 8.5 \\
    Random+KRR & 6.5 & 6.9 & 7.4 & 7.0 & 6.9 & 5.8 & 6.6 & 6.4 & 6.5 & 6.6 \\
    Nested-MIRT-VOpt & 10.9 & 10.0 & 7.2 & 7.9 & 10.5 & 10.5 & 10.1 & 9.0 & 9.5 & 7.0 \\
    SparseEval-MLP & 8.5 & 8.1 & 9.1 & 8.9 & 9.3 & 9.0 & 7.9 & 8.2 & 8.3 & 8.7 \\
    SparseEval-Linear & 8.3 & 8.9 & 9.3 & 8.4 & 9.2 & 7.9 & 8.9 & 9.3 & 8.5 & 7.5 \\
    tinyBenchmarks-IRT & 7.9 & 8.3 & 7.9 & 7.1 & 7.2 & 6.8 & 7.7 & 8.4 & 7.5 & 8.9 \\
    tinyBenchmarks-pIRT & 5.1 & 5.3 & 6.3 & 6.2 & 5.0 & 5.4 & 5.9 & 5.8 & 6.0 & 5.7 \\
    tinyBenchmarks-gpIRT & 5.9 & 5.2 & 5.8 & 6.0 & 5.4 & 5.9 & 6.1 & 6.5 & 6.0 & 7.2 \\
    \midrule
    DiscoRD & \underline{3.6} & \textbf{3.4} & \textbf{3.4} & \underline{4.0} & \underline{3.6} & \textbf{2.1} & \textbf{2.4} & \textbf{2.6} & \textbf{4.0} & \underline{4.5} \\
    \bottomrule
  \end{tabular*}
  \caption{\textbf{Mean rank of each method on the 31 metrics.} Ranks run from 1, the best, among the thirteen methods of Table~\ref{tab:cross-ecosystem}, and ties share the average rank. Each value averages over the settings counted in the first row. Best in bold, second best underlined.}
  \label{tab:appendix-ranks}
\end{table*}

\begin{table*}[t]
  \begin{minipage}[t]{0.485\textwidth}
  \centering
  \footnotesize\setlength{\tabcolsep}{4pt}
  \begin{tabular}{@{}lrrrr@{}}
    \toprule
    \multirow{2}{*}{Task} & \multicolumn{2}{c}{OLLB-150} & \multicolumn{2}{c}{OLLB-708} \\
    \cmidrule(lr){2-3}\cmidrule(lr){4-5}
    \hfill $A{=}$ & 20 & 100 & 20 & 100 \\
    \midrule
    bbh & \textbf{1.82} & \textbf{1.28} & \textbf{1.76} & \textbf{1.24} \\
    gpqa & \textbf{1.01} & \textbf{0.88} & \textbf{1.21} & \textbf{1.03} \\
    ifeval & \textbf{3.88} & 2.33 & 4.32 & 2.42 \\
    math\_lvl5 & \textbf{1.52} & \textbf{0.87} & 4.41 & 3.25 \\
    mmlu\_pro & \textbf{1.68} & \textbf{1.15} & \textbf{1.69} & \textbf{1.21} \\
    musr & \textbf{1.66} & \underline{1.28} & \textbf{1.58} & \underline{1.22} \\
    \midrule
    \textit{OLLB-temporal} \hfill $A{=}$ & 20 & 100 &  &  \\
    arc & \textbf{1.78} & \textbf{1.26} &  &  \\
    gsm8k & \underline{4.03} & 2.19 &  &  \\
    hellaswag & \textbf{1.52} & \underline{1.09} &  &  \\
    mmlu & \textbf{1.89} & \textbf{1.23} &  &  \\
    truthfulqa & \textbf{1.83} & \textbf{1.13} &  &  \\
    winogrande & \textbf{1.81} & \underline{1.55} &  &  \\
    \midrule
    \textit{DataDecide} \hfill $A{=}$ & 20 & 100 &  &  \\
    arc\_challenge & 2.38 & \underline{1.43} &  &  \\
    arc\_easy & \underline{3.40} & \textbf{1.78} &  &  \\
    boolq & 3.25 & \underline{2.06} &  &  \\
    csqa & 3.51 & \textbf{1.63} &  &  \\
    hellaswag & \textbf{2.85} & \textbf{1.39} &  &  \\
    openbookqa & \underline{2.14} & \underline{1.30} &  &  \\
    piqa & \textbf{2.59} & \textbf{1.36} &  &  \\
    socialiqa & \textbf{2.31} & \textbf{1.39} &  &  \\
    winogrande & \underline{3.43} & \textbf{2.11} &  &  \\
    \bottomrule
  \end{tabular}
  \caption{\textbf{Error of DiscoRD on each benchmark of OLLB and DataDecide.} MAE (\%). Lowest of all methods in bold, second lowest underlined.}
  \label{tab:appendix-pertask-ollb}
  \end{minipage}\hfill
  \begin{minipage}[t]{0.485\textwidth}
  \centering
  \footnotesize\setlength{\tabcolsep}{6pt}
  \begin{tabular}{@{}lrrr@{}}
    \toprule
    Task & $A{=}10$ & 20 & 50 \\
    \midrule
    arc\_challenge & \textbf{4.02} & \textbf{3.46} & \textbf{2.81} \\
    arc\_easy & \textbf{3.12} & \textbf{2.67} & \textbf{2.24} \\
    bbeh & \textbf{2.41} & \textbf{2.11} & \textbf{1.74} \\
    bbh & \textbf{5.82} & \textbf{4.98} & \textbf{3.92} \\
    bigcodebench & \textbf{5.38} & \underline{4.52} & \underline{3.45} \\
    boolq & \underline{5.84} & \underline{4.88} & 3.61 \\
    chembench & \textbf{5.55} & \underline{4.64} & \underline{3.55} \\
    commonsense\_qa & \textbf{3.34} & \textbf{2.93} & \textbf{2.40} \\
    drop & \textbf{7.78} & 6.38 & 4.72 \\
    finance\_fundamentals & \textbf{4.80} & \textbf{4.46} & \textbf{3.55} \\
    gsm8k & \textbf{4.73} & \textbf{4.01} & \textbf{3.18} \\
    gsm\_symbolic & \textbf{6.33} & \textbf{4.99} & \textbf{3.73} \\
    hellaswag & \textbf{4.68} & \textbf{3.93} & \textbf{3.23} \\
    ifeval & \textbf{6.53} & 5.74 & 4.27 \\
    math & \underline{7.19} & \underline{5.69} & 3.89 \\
    medqa & \textbf{5.14} & \textbf{4.16} & \textbf{3.32} \\
    mmlu & \textbf{3.83} & \textbf{3.33} & \textbf{2.83} \\
    mmlu\_pro & \textbf{4.62} & \textbf{3.84} & \textbf{3.05} \\
    paws & \textbf{5.36} & \underline{4.61} & \underline{3.48} \\
    piqa & \textbf{3.88} & \textbf{3.44} & \textbf{3.01} \\
    race\_h & \textbf{3.79} & \textbf{3.39} & \textbf{2.72} \\
    squad & \underline{8.48} & 6.76 & 4.89 \\
    truthfulqa & \textbf{8.00} & \underline{6.52} & 4.48 \\
    winogrande & \textbf{4.18} & \textbf{3.60} & \textbf{2.93} \\
    \bottomrule
  \end{tabular}
  \caption{\textbf{Error of DiscoRD on each benchmark of WILD.} MAE (\%), marked as in Table~\ref{tab:appendix-pertask-ollb}.}
  \label{tab:appendix-pertask-wild}
  \end{minipage}
\end{table*}

\subsection{Robustness to the anchor questions}
\label{app:budget}

Figure~\ref{fig:budget}a varies the questions each candidate answers, from
20 to 100 on OLLB and from 10 to 100 on WILD.
Figure~\ref{fig:stability}b estimates the same candidates on two independent
draws of anchor questions and compares the two estimated rankings. It uses
Kendall $\tau$ and the overlap of the two top tens, averaged over pairs of
draws. Methods that answer the same questions in every run keep their ranking
by construction and are left out.

DiscoRD has the lowest or second-lowest error at every budget, and nearly
every method improves with more questions. Its estimator alone needs 1.25 to
1.78 times as many questions to match the MAE of DiscoRD at 20 questions on
OLLB. DiscoRD's ranking changes least in all nine
OLLB and WILD settings (Table~\ref{tab:appendix-stability}).

The advantage does not hinge on one budget or one draw of questions. The
error of discordance retrieval falls as the budget grows, as
Proposition~\ref{prop:discordance} states.

\begin{table*}[t]
  \centering
  \footnotesize\setlength{\tabcolsep}{4.4pt}
  \begin{tabular*}{\textwidth}{@{\extracolsep{\fill}}lrrrrrrrrrrr@{}}
    \toprule
    \multirow{2}{*}{Method} & \multicolumn{2}{c}{OLLB-150} & \multicolumn{2}{c}{OLLB-708} & \multicolumn{2}{c}{\makebox[0pt]{OLLB-temporal}} & \multicolumn{3}{c}{WILD} & \multicolumn{2}{c}{\makebox[0pt]{DataDecide}} \\
    \cmidrule(lr){2-3}\cmidrule(lr){4-5}\cmidrule(lr){6-7}\cmidrule(lr){8-10}\cmidrule(lr){11-12}
    \hfill $A{=}$ & 20 & 100 & 20 & 100 & 20 & 100 & 10 & 20 & 50 & 20 & 100 \\
    \midrule
    AIPW & 0.68 & 0.78 & 0.74 & 0.82 & 0.73 & 0.80 & 0.42 & 0.54 & 0.68 & 0.38 & 0.65 \\
    BenchPress & 0.62 & 0.76 & 0.58 & 0.62 & 0.67 & 0.77 & \underline{0.43} & \underline{0.56} & \underline{0.70} & 0.47 & 0.70 \\
    Random+KRR & \underline{0.75} & \underline{0.83} & \underline{0.80} & \underline{0.86} & \underline{0.79} & \underline{0.86} & \underline{0.43} & 0.55 & 0.69 & \textbf{0.61} & \underline{0.76} \\
    SparseEval-MLP & \underline{0.75} & 0.82 & 0.79 & 0.85 & 0.78 & 0.85 & 0.30 & 0.41 & 0.54 & \underline{0.60} & 0.75 \\
    SparseEval-Linear & 0.74 & 0.82 & 0.79 & \underline{0.86} & 0.78 & 0.84 & -- & -- & -- & -- & -- \\
    tinyBenchmarks-IRT & 0.73 & 0.80 & 0.79 & 0.84 & 0.78 & 0.81 & -- & -- & -- & -- & -- \\
    tinyBenchmarks-pIRT & 0.69 & 0.79 & 0.75 & 0.82 & 0.74 & 0.80 & -- & -- & -- & -- & -- \\
    tinyBenchmarks-gpIRT & 0.69 & 0.79 & 0.75 & 0.82 & 0.74 & 0.80 & -- & -- & -- & -- & -- \\
    \midrule
    DiscoRD & \textbf{0.80} & \textbf{0.86} & \textbf{0.83} & \textbf{0.88} & \textbf{0.83} & \textbf{0.88} & \textbf{0.65} & \textbf{0.71} & \textbf{0.78} & \underline{0.60} & \textbf{0.77} \\
    \bottomrule
  \end{tabular*}
  \caption{\textbf{Rank stability in the eleven settings of OLLB, WILD and DataDecide.} Kendall $\tau$ between the rankings estimated from two draws of anchor questions, higher is more stable. A dash marks a method that answers the same questions in every run. Best in bold, second best underlined.}
  \label{tab:appendix-stability}
\end{table*}

\subsection{Generalising to other estimators}
\label{app:transfer}

Figure~\ref{fig:transfer}c fuses the two discordance predictors with each of
five published methods, as in Appendix~\ref{app:discord}. The discordance
predictors read only the method's own anchor questions, and the score distance uses the method's own estimates.
Figure~\ref{fig:transfer}c averages the six OLLB settings.
Table~\ref{tab:appendix-transfer} gives every setting of OLLB and DataDecide
with paired tests.

The weaker methods gain more. Over the OLLB settings, AIPW falls from
5.5\% to 3.6\% MAE, tinyBenchmarks-gpIRT from 4.2\% to 3.4\% and mRMR+KRR
from 3.9\% to 3.4\%. These three gain significantly in every setting of OLLB
and DataDecide. Random+KRR and SparseEval-Linear stay within 2\% of their
error. The candidates answer no extra question.

Discordance retrieval needs only the anchor answers that a method already
has. Estimators of different kinds can therefore supply the consensus estimate,
and those with more room to improve gain more, in line with
Proposition~\ref{prop:trust}.

\begin{table*}[t]
  \centering
  \footnotesize\setlength{\tabcolsep}{6.5pt}
  \begin{tabular*}{\textwidth}{@{\extracolsep{\fill}}lrrrrrrrr@{}}
    \toprule
    \multirow{2}{*}{Method} & \multicolumn{2}{c}{OLLB-150} & \multicolumn{2}{c}{OLLB-708} & \multicolumn{2}{c}{\makebox[0pt]{OLLB-temporal}} & \multicolumn{2}{c}{\makebox[0pt]{DataDecide}} \\
    \cmidrule(lr){2-3}\cmidrule(lr){4-5}\cmidrule(lr){6-7}\cmidrule(lr){8-9}
    \hfill $A{=}$ & 20 & 100 & 20 & 100 & 20 & 100 & 20 & 100 \\
    \midrule
    AIPW & \textbf{$-$35.6} & \textbf{$-$24.6} & \textbf{$-$41.5} & \textbf{$-$28.5} & \textbf{$-$34.9} & \textbf{$-$27.6} & \textbf{$-$40.9} & \textbf{$-$23.9} \\
    mRMR+KRR & \textbf{$-$9.6} & \textbf{$-$11.9} & \textbf{$-$7.3} & \textbf{$-$7.4} & \textbf{$-$19.3} & \textbf{$-$27.1} & \textbf{$-$0.5} & \textbf{$-$4.1} \\
    Random+KRR & +0.9 & 0.0 & +0.2 & $-$0.8 & +0.7 & $-$0.6 & +0.5 & \textbf{$-$1.9} \\
    SparseEval-Linear & +0.8 & $-$0.3 & 0.0 & \textbf{$-$1.4} & +1.9 & $-$0.3 & -- & -- \\
    tinyBenchmarks-gpIRT & \textbf{$-$13.7} & \textbf{$-$22.6} & \textbf{$-$19.1} & \textbf{$-$25.5} & \textbf{$-$10.9} & \textbf{$-$32.2} & \textbf{$-$8.5} & \textbf{$-$13.8} \\
    \bottomrule
  \end{tabular*}
  \caption{\textbf{Five published methods with the two discordance predictors.} Relative change in MAE (\%) of each method in the settings of OLLB and DataDecide, where negative values are more accurate. The discordance predictors read only the method's own anchor questions. Significant gains in bold.}
  \label{tab:appendix-transfer}
\end{table*}

\section{Ablations in detail}
\label{app:ablation-detail}

\subsection{The parts of DiscoRD}
\label{app:parts}

The upper block of Table~\ref{tab:ladder} adds to the anchor mean the average
local correction of a group of past models. The group is the whole memory,
the candidate's stratum of anchor means or its nearest neighbours under each
distance. The strata are $Q$ quantiles of the anchor mean over the memory.
The lower block removes the two discordance predictors, with and without
weight smoothing. It also replaces the fitted weights by equal weights or
keeps only the best single predictor on the validation set.

Each correction lowers the error of the anchor mean in all eleven settings,
and DiscoRD is 9\% to 47\% below the best of them. Removing the two
discordance predictors raises the error in every setting, by up to 31\% on WILD. The rise grows with the budget in every ecosystem and is largest on WILD, where the consensus estimate errs more. On OLLB, removing them also lowers Recall@10 and top-20 Spearman in every setting and raises regret@1 by 5\% to 40\%, while MAE rises by at most 7\%. The best single predictor is worse in every setting, by 2.5\% to
27.5\%.

Corrections from closer past models are more accurate, in line with
Proposition~\ref{prop:discordance}. Both families of predictors and the
fitted fusion contribute to the accuracy of DiscoRD, in line with Proposition~\ref{prop:trust}. Selection rests on the errors at the top of the ranking (Proposition~\ref{prop:selection}), where the consensus predictors err more (Figure~\ref{fig:shrinkage}c).

\subsection{Sources of the gain}
\label{app:k}

Figure~\ref{fig:attribution}a changes one part of a discordance predictor at
a time. Four changes concern its design. These are the rule for ties, the
distance, weighting by distance and copying every entry of the memory four
times. Two concern what the memory holds. These are four times as many
independent past models, and the nearest past models by their answers in
place of random past models of the same stratum.
Figure~\ref{fig:attribution}d splits the second of these into choosing the
nearest neighbours and weighting them by distance, in four OLLB memories at
three budgets.

The design changes move the error by at most 4.7\% in any setting. The two
changes to the memory lower it by at least 6.3\% and 11.0\% in every setting,
and the two groups never overlap. Choosing the nearest neighbours lowers the
error by 11\% to 49\%, and weighting them by distance adds at most 4.7\%
on top. The gain from choosing them grows with the memory, from 640 to 2,585
and 4,155 past models. Fixing the number of neighbours to any value of the
grid changes the error of DiscoRD by at most 2.5\% on OLLB-708. Four times as many
independent past models help about three times as much as four copies of the
memory (Table~\ref{tab:appendix-memory-sources}).

Proposition~\ref{prop:discordance} bounds the error by how alike the
neighbours answer. This depends on what the
memory holds.

\begin{table}[t]
  \centering
  \footnotesize\setlength{\tabcolsep}{3.8pt}
  \begin{tabular}{@{}lrrrrrr@{}}
    \toprule
    \multirow{2}{*}{Memory} & \multicolumn{2}{c}{OLLB-150} & \multicolumn{2}{c}{OLLB-708} & \multicolumn{2}{c}{\makebox[0pt]{OLLB-temporal}} \\
    \cmidrule(lr){2-3}\cmidrule(lr){4-5}\cmidrule(lr){6-7}
    \hfill $A{=}$ & 20 & 100 & 20 & 100 & 20 & 100 \\
    \midrule
    Copies $\times2$ & 2.23 & 2.67 & 3.67 & 3.00 & 2.22 & 1.89 \\
    Copies $\times4$ & 1.93 & 3.02 & 3.92 & 3.42 & 2.53 & 0.77$^{\circ}$ \\
    Sources $\times2$ & 4.58 & 5.01 & 5.87 & 5.55 & 3.98 & 3.92 \\
    Sources $\times4$ & 8.27 & 9.06 & 10.00 & 10.55 & 7.96 & 6.32 \\
    \bottomrule
  \end{tabular}
  \caption{\textbf{Independent sources against copies, for Discordance Response-kNN.} Reduction in MAE (\%) when a memory of a quarter of the past models is copied $k$ times or grown to $k$ times as many models. All differences are significant except $^{\circ}$.}
  \label{tab:appendix-memory-sources}
\end{table}

\subsection{Scaling with the memory and the budget}
\label{app:scaling}

Figure~\ref{fig:scaling}b removes near duplicates from the memory of
OLLB-4155 and subsamples it to 320, 640, 1,280, 2,560 and 4,096 past models,
at seven budgets. The memory gain is the error that DiscoRD removes relative to its
estimator alone, and the error of the estimator does not depend on the
memory. Figure~\ref{fig:scaling}e reports the discordance gain per benchmark
at the budgets of each ecosystem. It is the error that the two discordance
predictors remove, relative to the error of the estimator.

The memory gain rises with the memory at every budget, and it is largest at
five questions for every size of memory. The median discordance gain rises
with the budget in each ecosystem, from 1.0\% to 10.9\% on WILD, from 0.5\%
to 2.8\% on OLLB and from 0.1\% to 2.8\% on DataDecide.

With more questions the memory has less to add overall, and more of what it
adds comes from the discordance predictors. This matches
Proposition~\ref{prop:trust}, under which the trust in discordance rises with
the budget, and Corollary~\ref{cor:threshold}, under which discordance
retrieval has the smaller error beyond a budget threshold.

\section{Analyses in detail}
\label{app:analysis-detail}

\subsection{The two rulers}
\label{app:rulers}

Figure~\ref{fig:mismatch}d ranks the thirteen methods of
Table~\ref{tab:cross-ecosystem} by MAE and by regret@1 on OLLB-708 at 20
questions. Figure~\ref{fig:mismatch}e takes 20 methods, the thirteen and
seven predictors and variants of DiscoRD. It measures by rank correlation how
alike each pair of rulers orders them, as the median over the six OLLB
settings. Its diagonal compares each ruler with itself across two halves of
the runs. Figure~\ref{fig:mismatch}f subsamples the candidates from 30 to all
and tracks the agreement with the MAE ranking.

DiscoRD comes first under both rulers in Figure~\ref{fig:mismatch}d, while
seven of the other twelve methods move by five places or more. Each ruler
agrees with itself at 0.91 to 1.00 across halves of the runs. MAE agrees with
regret@1 at only 0.04, with top-20 Spearman at 0.17 and with Recall@10 at
0.33, against 0.59 with the Spearman correlation over all candidates. In all
six settings the gap between MAE and regret@1 widens as the candidates grow
in number.

Rulers of the very top judge methods differently from MAE, and the top weighs
less in MAE as the candidate set grows (Proposition~\ref{prop:selection}). Selection therefore needs a ruler of
its own.

\subsection{The pull on the strongest candidates}
\label{app:removal}

\begin{figure}[t]
  \centering
  \includegraphics[width=\columnwidth]{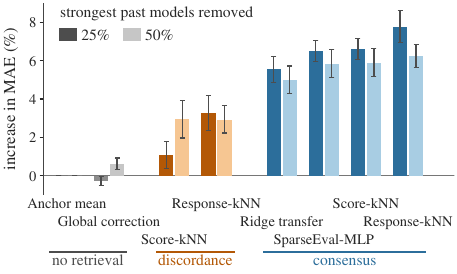}
  \caption{\textbf{Removing the strongest past models from the memory of
    DataDecide.} Increase in MAE (\%) of each predictor when the strongest
    25\% (dark) or 50\% (light) are removed, over nine benchmarks, with
    bootstrap 95\% intervals. Consensus predictors lose more than discordance
    predictors.}
  \label{fig:appendix-removal}
\end{figure}

Figure~\ref{fig:shrinkage}c sorts the candidates of each of the eleven
settings into ten bins by true score and plots the mean signed error per bin.
The consensus curve is the median of the four consensus predictors, and the
discordance curve is the mean of the two discordance predictors.
Figure~\ref{fig:shrinkage}f locates the true champion in the estimated
ranking of the 708 candidates of OLLB-708 at 20 questions, averaged over
runs. Figure~\ref{fig:appendix-removal} removes the strongest 25\% or 50\% of
past models from the memory of DataDecide, over nine benchmarks and 270
paired units.

In every setting the consensus predictors underestimate the strongest bin,
by 1.2 to 7.4 percentage points, and overestimate the weakest. At the
strongest bin the discordance predictors are 0.9 to 6.9 percentage points
higher in every setting and within 1.4 of the truth. DiscoRD places the
champion at rank 43.5 on average, against 56.6 to 142.8 for its predictors.
It also has the lowest MAE. Removing the strongest quarter of the memory raises the error of
the consensus predictors by 5.6\% to 7.8\%, against 1.1\% and 3.2\% for the
discordance predictors. The same holds when half is removed, and the anchor
mean is unaffected.

Consensus retrieval pulls estimates towards the bulk of the memory. The
pull is strongest at the top, where Proposition~\ref{prop:ceiling} caps the
estimates at the memory ceiling.
Discordance retrieval keeps the candidate's own deviation from its
neighbours. This keeps the strongest candidates near their true scores.

\subsection{The cost of an ensemble}
\label{app:cost}

The ensemble of Figure~\ref{fig:cost}a--b combines the published methods of
Table~\ref{tab:cross-ecosystem}, and each candidate answers the union of
their questions. Figure~\ref{fig:cost}a counts the union per benchmark and
budget as a multiple of the reported budget. Figure~\ref{fig:cost}b compares
the ensemble with DiscoRD at the same reported budget and at matched
questions, where DiscoRD answers about as many questions as the union.

The union averages 3.3 to 4.9 times the reported budget, 3.29 to 3.79 on
OLLB, 4.32 to 4.82 on DataDecide and 4.64 to 4.91 on WILD. At the same
reported budget the ensemble's MAE is 11\% to 23\% lower, since it answers
several times more questions. At matched questions it is 12\% to 43\% higher.
On WILD and OLLB it also selects worse on regret@1, Recall@10 and top-20
Spearman. Counted in tokens on WILD, the multiple barely changes.

A cost counted by the reported budget hides the union. At equal cost, fusing
predictors that read one shared set of anchor questions is more accurate.

\subsection{Closeness of the neighbours}
\label{app:density}

Figure~\ref{fig:density}c covers 13 combinations of OLLB candidate set and
budget. Closeness is the distance from a
candidate to its nearest past models, computed on the anchor answers alone.
The candidates are split into ten bins of equal size by closeness. The gain
is the error removed by taking the corrections of the nearest past models
instead of the average correction of the candidate's stratum.

In every combination the gain falls from the closest bin to the
farthest. All 13 rank correlations between bin and gain have the same sign, with
a median of $-0.93$.

Proposition~\ref{prop:discordance} bounds the error by how alike the
neighbours answer, and closer neighbours make the bound smaller. Closeness
needs only the anchor answers, so it is known before deployment.

\subsection{The spread of the candidates}
\label{app:spread}

Figure~\ref{fig:dispersion}d--f use the 24 WILD benchmarks at 10, 20 and 50
questions. The gain is the error that the two discordance predictors remove,
relative to DiscoRD without them. Spread is measured in three ways, by the
true scores of the candidates, by the scores in the memory and by an estimate
from the anchor answers of the candidates. Figure~\ref{fig:dispersion}e
reports rank correlations over the 24 benchmarks with bootstrap 95\%
intervals. Figure~\ref{fig:dispersion}f repeats the anchor estimate on each
single run, 30 runs per budget.

The gain rises from the narrowest third of the benchmarks to the widest at
every budget, with medians of 1.1\%, 5.3\% and 11.3\% at 10 questions and of
13.0\%, 19.6\% and 28.2\% at 50. All three measures of spread correlate with
the gain, at 0.74 to 0.77 for the true spread, 0.73 to 0.80 for the spread of
the memory and 0.67 to 0.75 for the anchor estimate. The anchor estimate of a
single run is significant in 29, 30 and 30 of the 30 runs.

A wider spread places the strongest and weakest candidates farther from the
bulk of the memory, where consensus predictors pull estimates the most
(Figure~\ref{fig:shrinkage}c). Only the anchor estimate exists before
deployment, and it predicts the gain about as well as the true spread.

\section{Further related work}
\label{app:related}

Further sparse evaluation methods learn item response models
\citep{rodriguez-etal-2021-evaluation,ICLR2025_4ebc2658,pmlr-v267-truong25c,truong2026itemresponsescalinglaws,habba2026growingpainsextensibleefficient}
or factors of a score matrix
\citep{NEURIPS2024_1cded4f9,ICLR2025_bf5e4b85,zeng2026dontneedruneval}, and
some pick questions for each candidate as its answers arrive
\citep{NEURIPS2024_874067ce,pmlr-v267-li25bp}. Further work gives the
difference estimator valid confidence intervals
\citep{angelopoulos2024ppiefficientpredictionpoweredinference} and uses it to
evaluate LLMs with a judge model and a few human labels
\citep{gligoric-etal-2025-unconfident,pmlr-v267-boyeau25a,chen2026efficient}.
The prediction can also come from a model fitted on the records of past models \citep{wu2026efficientevaluationllmperformance}. Other work chooses which items to label, so that fewer labels suffice
\citep{pmlr-v139-kossen21a,NEURIPS2025_fdb11be1,pmlr-v235-zrnic24a}. Studies of LLM evaluation treat the full ranking, the best model and the scores as separate goals \citep{NEURIPS2024_cd47cd67}, some count how often small experiments pick the better option \citep{magnusson2025datadecide,NEURIPS2025_18b3b294}, and leaderboard
ranks move under small changes to a benchmark
\citep{alzahrani-etal-2024-benchmarks}. A further line spends a small
labelling budget on finding the best model directly
\citep{pmlr-v28-karnin13,pmlr-v258-okanovic25a,ashury-tahan-etal-2024-label}.

\section{Use of AI assistants}
\label{app:ai}

We used AI assistants to help with coding and with writing and polishing the
text. The authors reviewed and revised all code, results and text, and take
full responsibility for the content.

\end{document}